%% file: main.tex
\documentclass[preprint,12pt,number,sort&compress]{elsarticle}
\input{preamble}
\journal{Building and Environment}
\begin{document}
\begin{frontmatter}
\title{Pollutant Dispersion in Consecutive Urban Street Canyons with Void-Deck Buildings: A Numerical Study}

\author[aub]{Charbel Ziade}
\author[princeton]{Elie Bou-Zeid}
\author[aub]{Issam Lakkis\corref{cor1}}
\ead{il01@aub.edu.lb}
\cortext[cor1]{Corresponding author}
\address[aub]{Department of Mechanical Engineering, American University of Beirut, Beirut, Lebanon}
\address[princeton]{Department of Civil and Environmental Engineering, Princeton University, NJ, USA}

\begin{abstract}
Urban building geometry plays an important role in street-canyon ventilation and pollutant dispersion, with void-deck buildings offering a potential passive ventilation strategy. Although previous studies have demonstrated the ventilation benefits of void decks, their influence on pollutant transport across consecutive street canyons has received limited attention. This study investigates the influence of void decks on pollutant dispersion and accumulation in consecutive street canyons. Steady two-dimensional Reynolds-averaged Navier–Stokes (RANS) simulations are performed for an array of seven buildings forming six consecutive street canyons at aspect ratios of 0.5, 1, and 2. Traffic emissions are considered to be the pollution source in this study, and they are represented by a continuous ground-level source of $\mathrm{NO}_2$ in each canyon, treated as a passive scalar.
Results show that compared with conventional grounded buildings, void-deck configurations generally reduce pollutant concentrations in upstream canyons, although this advantage diminishes downstream due to pollutant accumulation. Nevertheless, void decks yield lower array-averaged pollutant concentrations.
At an aspect ratio of 1, approximately 90\% of the pollutant concentration in the last two void-deck canyons originates from upstream emission sources, compared with 22–23\% in their grounded counterparts. The reduction in array-averaged pollutant concentration relative to grounded buildings reaches approximately 10\%, 15\%, and 69\% at aspect ratios of 0.5, 1, and 2, respectively. These findings demonstrate that the overall effectiveness of void decks in reducing pollutant concentrations does not necessarily translate into uniform improvements across consecutive street canyons, highlighting the importance of evaluating their performance at both the individual canyon and array levels.
\end{abstract}
\end{frontmatter}
\input{manuscript}
\bibliographystyle{elsarticle-num}
\bibliography{references}
\end{document}

%% file: preamble.tex
\usepackage{xcolor}
\usepackage{graphicx,latexsym,array,adjustbox}
\definecolor{phosphorescentgreen}{RGB}{57,255,20}
\usepackage{subcaption}
\usepackage{amsmath} 
\usepackage{amssymb}
\usepackage{amsxtra}
\usepackage[
    a4paper,
    left=2.5cm,
    right=2.5cm,
    top=2.5cm,
    bottom=2.5cm
]{geometry}

\usepackage{float}
\usepackage{tabularx}
\usepackage{enumitem}

\usepackage{tikz}
\usetikzlibrary{arrows.meta, positioning}
\usepackage{pgfplots}
\pgfplotsset{compat=1.18}
\usepackage{xcolor}
\usepackage[normalem]{ulem}

\usepackage{placeins}

\usepackage{booktabs}
\usepackage{multirow}

\definecolor{ps1}{HTML}{1D3557}
\definecolor{ps2}{HTML}{2C6E91}
\definecolor{ps3}{HTML}{3A9E9A}
\definecolor{ps4}{HTML}{8DBF7A}
\definecolor{ps5}{HTML}{E9C46A}
\definecolor{ps6}{HTML}{E76F51}

\newcommand{\localhalfwidth}{0.31}   
\newcommand{\locallw}{1.6pt}         
\tikzset{local outline/.style={draw=black!85, line width=\locallw,
                               line join=miter, fill=none}}
\newcommand{\localoutline}[3]{%
    \coordinate (local#1-sw) at (axis cs:{#1-\localhalfwidth},{#2});
    \coordinate (local#1-ne) at (axis cs:{#1+\localhalfwidth},{#2+#3});}
\usepackage[hidelinks]{hyperref}

%% file: manuscript.tex
\section{Introduction}
Rapid urbanization has concentrated population, traffic, and economic activity within relatively limited land areas, increasing both pollutant emissions and human exposure. Air pollution is estimated to cause millions of premature deaths each year, with particulate matter (PM), nitrogen oxides ($\mathrm{NO_x}$) and carbon monoxide (CO) among the pollutants of greatest concern~\cite{WorldHealthOrganization2021AirQuality}. Much of this exposure occurs near the street level, in spaces where people work, walk, and live. Consequently, street ventilation plays a key role in the dispersion of pollutants and how much pollutant people actually breathe.

The airflow and ventilation characteristics of urban street canyons are strongly influenced by the surrounding building geometry, which governs the interaction between the approaching wind and the flow within the canyon. Geometric characteristics such as building height, street width, and the arrangement of adjacent buildings influence the development of recirculation regions and the exchange of air with the atmosphere. Among these characteristics, the canyon aspect ratio, defined as the ratio of building height to street width, is known to affect the internal flow structure, with a primary vortex typically forming at an aspect ratio of around 1 and multiple vortices potentially developing in deeper canyons~\cite{Oke1988StreetClimate,Depaul1986A-mirormmiCANYON,Pavageau1997AModels,Jeong2002ApplicationCanyon}. These vortical flow structures influence pollutant transport and retention, as demonstrated by previous investigations of concentration distributions within isolated street canyons~\cite{Depaul1986A-mirormmiCANYON,BaikACanyons,MeroneyAWindCanyons}. However, real urban environments often consist of consecutive canyons, where the presence of surrounding buildings introduces additional interactions between adjacent flow regions. Such configurations tend to have lower air-exchange rates than isolated canyons~\cite{Mei2019StreetSimulations}.

Building porosity has been proposed as a passive ventilation strategy~\cite{Ng2013TurbulentChannel,Yuan2012BuildingStudy,Voordeckers2021GuidelinesPlanning}, and void-deck buildings (buildings with open ground levels) are a common realization of it. Isolated-building studies show that taller void decks improve pedestrian-level ventilation~\cite{Tse2017AdoptingEnvironment}, and that openings on lower floors reduce pollution exposure more than those on upper floors~\cite{Sha2018TheModels}.  In a single canyon, void decks on both buildings can increase the purging flow rate by up to 38-fold relative to conventional buildings~\cite{Sin2022EffectsCanyons}, with further gains from taller or asymmetrically placed decks~\cite{Sin2023EvaluationDecks}. Extending the geometry to a sequence of canyons, void decks induce a secondary counter-rotating vortex, enhancing pedestrian-level wind speeds throughout the array~\cite{ChewPedestrian-levelDecks}. However, this array-scale result concerns ventilation rather than pollutant transport: because the void-deck opening creates a direct pathway between successive canyons, an improved flow field in one canyon says nothing about whether pollutant concentration in the next one rises or falls as a result. Pollution dispersion with void decks, by contrast, has mostly been examined in isolated buildings or single canyons, and has received little attention in a connected, multi-canyon street. This raises the question of how void decks affect pollutant exchange between canyons in a connected, multi-canyon street, and how that exchange depends on the canyon aspect ratio. This study addresses this question using steady two-dimensional RANS simulations of a seven-building, six-canyon array in grounded (conventional) and void-deck building configurations across a range of aspect ratios.
The specific objectives are:
\begin{itemize}
    \item To establish a two-dimensional RANS framework for pollutant dispersion in consecutive street canyons, using a single-canyon experimental benchmark for validation.
    \item To investigate pollutant accumulation across consecutive street canyons and quantify the contributions of local and upstream sources to the pollutant concentration within each canyon.
    \item To quantify the effect of aspect ratio on the pollutant distribution in the canyons.
\end{itemize}


\section{Methodology}
\subsection{Domain and Geometry}
\begin{figure}[!htbp]
    \centering
    \includegraphics[width=\linewidth]{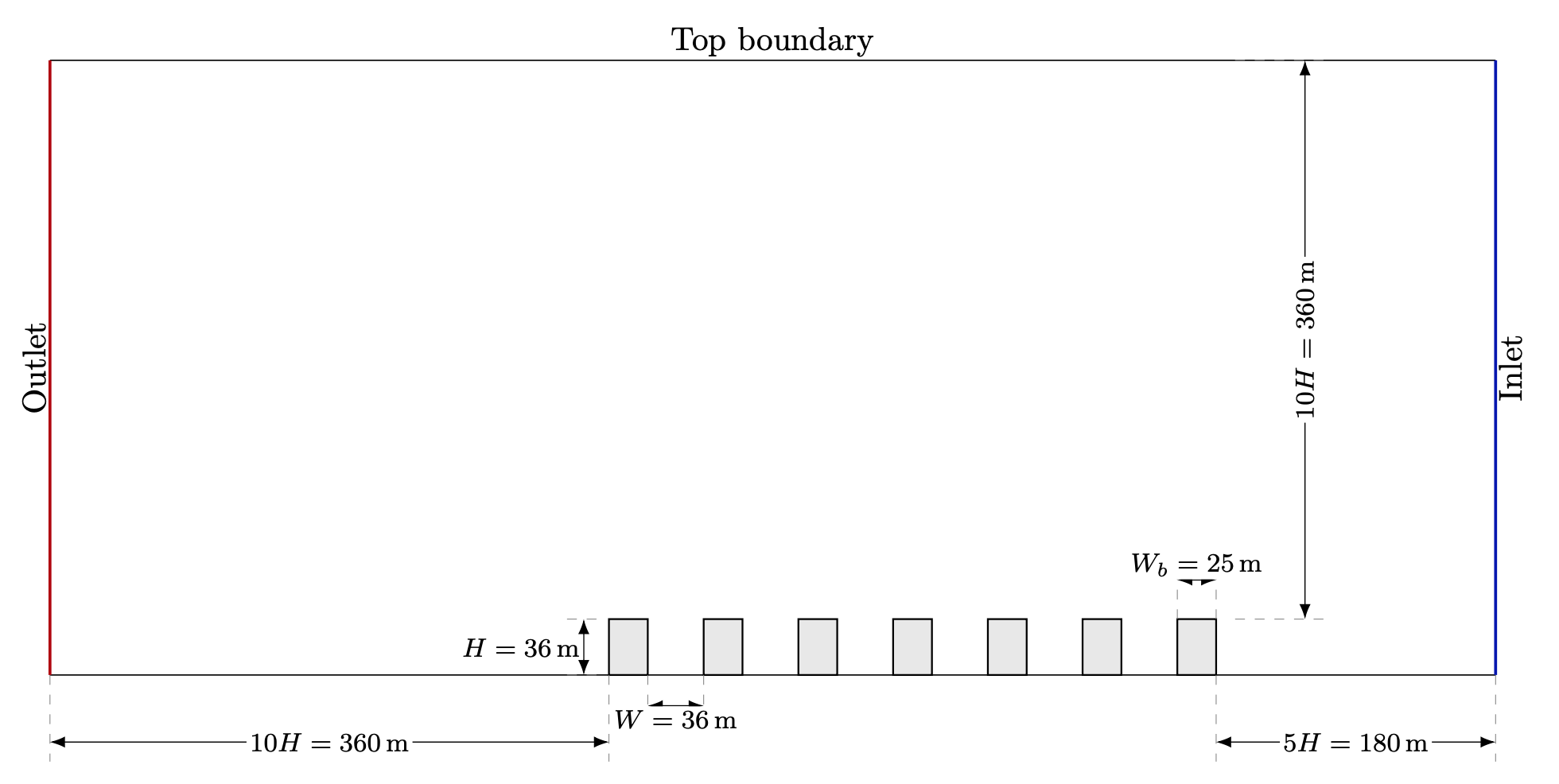}
    \caption{Schematic representation of the two-dimensional computational domain and urban-canyon geometry for grounded buildings.}
    \label{fig:2d_domain_grounded}
\end{figure}

\begin{figure}[!htbp]
    \centering
    \includegraphics[width=\linewidth]{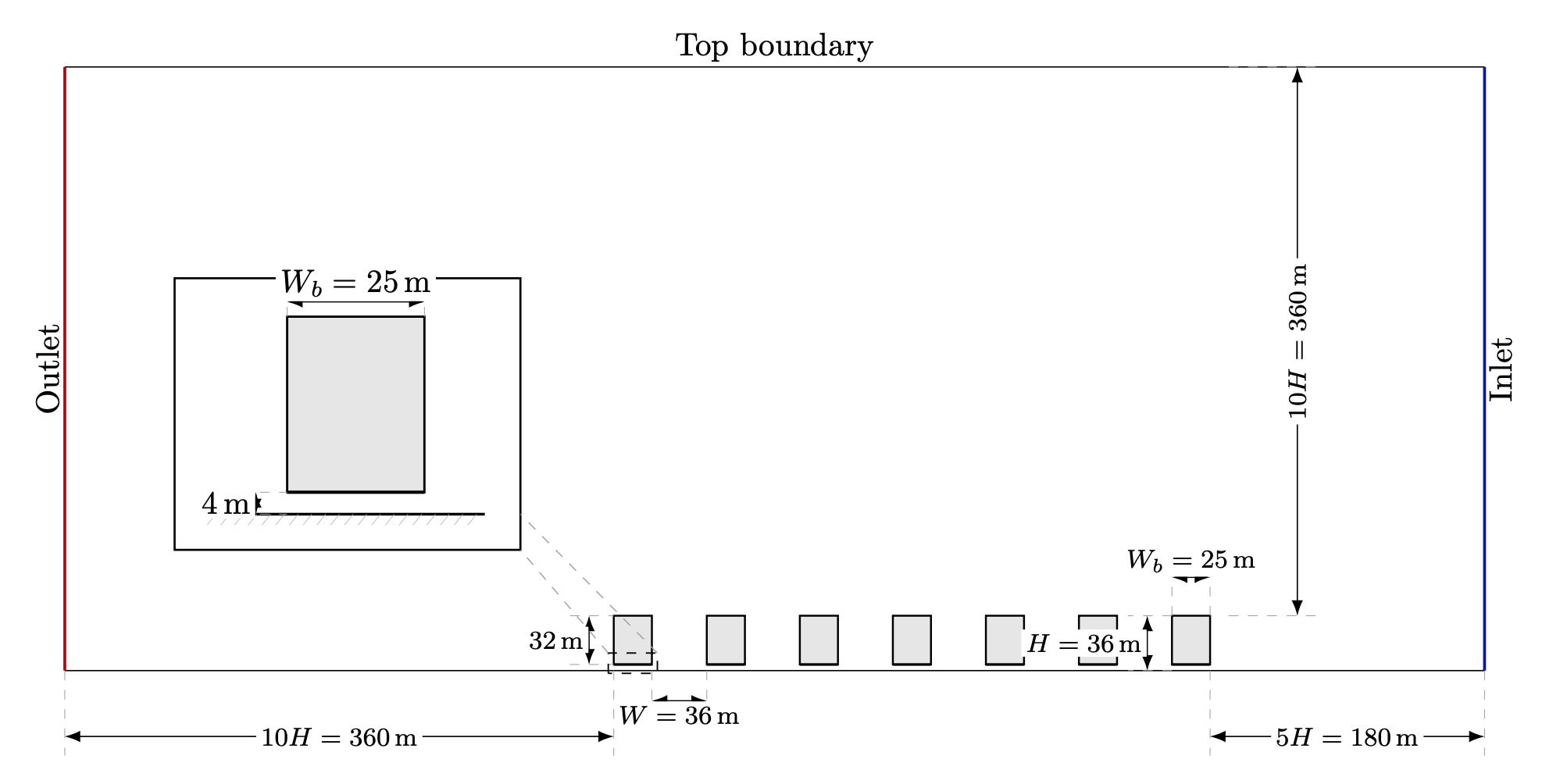}
    \caption{
        Schematic representation of the two-dimensional computational domain
        with void-deck buildings.
    }

    \label{fig:void_deck_domain}
\end{figure}

The two-dimensional geometry consists of seven identical buildings arranged in a row, forming six consecutive street canyons. Two configurations are compared: \emph{grounded buildings} (Figure~\ref{fig:2d_domain_grounded}), with building height ${H_b} = 36\,{m}$ and width ${W_b} = 25\,{m}$; and \emph{void-deck buildings} (Figure~\ref{fig:void_deck_domain}), with a $4\,{m}$ open clearance at ground level beneath a $32\,{m}$ building, giving the same $36\,{m}$ overall roofline as the grounded case.
\\Keeping the total building height the same in both configurations allows the effect of the void-deck opening to be examined independently of changes in building height. The building geometry was developed based on the configuration investigated by Ammar et al. \cite{Ammar2026}, with modifications introduced to represent consecutive urban street canyons. 

The canyon aspect ratio, $AR = H/W$, was varied by changing the building height while holding canyon width ($W = 36\,m$), void-deck height, and pollution source height fixed, giving $AR = 0.5, 1,$ and $2$. These values were chosen using morphological data provided by Beirut Urban Lab, which reports a mean canyon aspect ratio of 1.25 with a standard deviation of 0.77 across the city; $AR = 0.5$ and $AR = 2$ correspond to approximately one standard deviation below and above this mean, with $AR = 1$ as the baseline. Because $W_b$, void-deck height, and source height are held fixed in absolute terms while $H$ changes, the resulting comparison reflects the combined effect of building height and aspect ratio at fixed street-level dimensions, rather than a geometric scaling of the canyon alone; this should be kept in mind when attributing the aspect-ratio trends reported in Section~\ref{sec:ar-results} to $AR$ specifically.

The void decks are modeled as unobstructed openings, without explicitly representing structural columns. This simplification is adopted because a two-dimensional cross-section cannot accommodate columns without blocking the openings entirely. Although previous studies suggest that columns have a limited influence on the airflow~\cite{Nevers2024CFDApproach} their omission remains an idealization of the actual building geometry. The present study also includes three-dimensional simulations to investigate the influence of spanwise flow and finite building depth on pollutant dispersion (Section~\ref{sec:verification}), while retaining the assumption of unobstructed void decks.

The computational domain extends $5H$ upstream of the first building, $10H$ downstream of the last, and $10H$ above the roofline. These dimensions are consistent with the domain-sizing recommendations for urban CFD provided in~\cite{Tominaga2008AIJBuildings}.

\subsection{Governing equations}

Airflow is solved as steady, incompressible, two-dimensional RANS in ANSYS Fluent (2024R1), using the standard $k$-$\varepsilon$ turbulence model~\cite{Launder1974} with standard wall functions. This model was retained over its RNG, realizable, and SST $k$-$\omega$ alternatives because it has shown the closest overall agreement with wind-tunnel and LES reference data among RANS models for canyon-flow configurations~\cite{Zheng2021CFDLES}; the sensitivity of the present results to this choice is quantified in Section~\ref{sec:turbulence}. The governing equations for steady, incompressible,
two-dimensional turbulent flow are given by the
Reynolds-averaged continuity and momentum equations:

\begin{equation}
\nabla \cdot \overline{\mathbf{u}} = 0,
\label{eq:continuity}
\end{equation}

\begin{equation}
\rho
\left(
\overline{\mathbf{u}} \cdot \nabla
\right)
\overline{\mathbf{u}}
=
-\nabla \overline{p}
+
\mu \nabla^2 \overline{\mathbf{u}}
-
\rho \nabla \cdot \mathbf{R},
\label{eq:momentum}
\end{equation}
where $\overline{\mathbf{u}} =
(\overline{u},\overline{v})^{\mathrm{T}}$
is the mean velocity vector, $\overline{p}$ is the
mean pressure, $\rho$ is the fluid density, and
$\mu$ is the dynamic viscosity. The differential
operators in the two-dimensional Cartesian coordinate
system are defined as

\begin{equation}
\nabla =
\mathbf{e}_x \frac{\partial}{\partial x}
+
\mathbf{e}_y \frac{\partial}{\partial y},
\qquad
\nabla^2 =
\frac{\partial^2}{\partial x^2}
+
\frac{\partial^2}{\partial y^2},
\label{eq:operators}
\end{equation}
where $\mathbf{e}_x$ and $\mathbf{e}_y$ are the
Cartesian unit vectors. The Reynolds-stress
correlation tensor is given by

\begin{equation}
\mathbf{R} =
\overline{\mathbf{u}' \otimes \mathbf{u}'}
=
\begin{pmatrix}
\overline{u'u'} & \overline{u'v'} \\
\overline{u'v'} & \overline{v'v'}
\end{pmatrix},
\label{eq:reynolds_stress}
\end{equation}
and accounts for the influence of turbulent velocity
fluctuations on the mean flow. The standard
$k$--$\varepsilon$ model is closes the
Reynolds-stress terms through the Boussinesq
eddy-viscosity hypothesis.

Pollutant transport is modeled by treating Nitrogen Dioxide ($\mathrm{NO_2}$) as a passive, non-reactive scalar. Its transport is governed by the steady advection--diffusion equation
\begin{equation}
\label{eq:species_transport}
\nabla \cdot (\rho \mathbf{u} Y_i) = \nabla \cdot (\rho D_{\mathrm{eff}} \nabla Y_i) + S_i,
\end{equation}
where $Y_i$ is the $\mathrm{NO_2}$ mass fraction and $S_i$ the volumetric source term. The effective diffusivity combines molecular and turbulent contributions,
\begin{equation}
{D_\mathrm{{eff}}} = D_\mathrm{m} + \frac{\mu_t}{\rho \, Sc_t},
\end{equation}
where $Sc_t$ is the turbulent Schmidt number. A default value of $Sc_t = 0.7$ was adopted for all production runs, following recommendations for multiple-canyon configurations~\cite{Tominaga2007TurbulentSchmidt}, in preference to the $Sc_\mathrm{t} = 0.3$ commonly calibrated for isolated-canyon studies~\cite{Zheng2021CFDLES,Huang2019EffectsCanyon,Sin2022EffectsCanyons}; the resulting sensitivity of the reported concentrations to this choice is quantified in Section~\ref{sec:verification} and should be considered alongside the validation reported in Section~\ref{sec:validation}.

\subsection{Boundary conditions}

Table~\ref{tab:bcs} summarizes the boundary conditions applied to each face of the domain. 

A power-law velocity profile was prescribed at the inlet to account for the nonlinear vertical variation of wind velocity induced by surface roughness. This formulation provides a simple empirical representation of the atmospheric boundary layer, with an exponent of 0.28 adopted to characterize the wind shear associated with relatively rough urban terrain, consistent with the velocity profile employed by Meroney et al.~\cite{MeroneyAWindCanyons} in their experimental investigation.

The inlet velocity follows a power-law profile,

\begin{equation}
    u(z) = U_{\mathrm{ref}}
    \left( \frac{z}{z_{\mathrm{ref}}} \right)^{\alpha}
\end{equation}
where $U_{\mathrm{ref}} = 2\,m/s$,
$z_{\mathrm{ref}} = 36\,m$, and
$\alpha = 0.28$

The same physical inlet profile, with $z_{\mathrm{ref}}$
fixed at the baseline canyon height, was applied to all
aspect-ratio cases. Consequently, $z_{\mathrm{ref}}$
coincides with the roofline only for $AR = 1$, and
represents a fixed physical reference height rather
than one rescaled to each case's building height
for $AR = 0.5$ and $AR = 2$.

Inlet turbulence quantities follow the equilibrium
atmospheric boundary-layer profiles
\cite{RichardsHoxey1993}:

\begin{equation}
    \begin{aligned}
        k(z) &= \frac{u_*^2}{\sqrt{C_\mu}} \\[6pt]
        \varepsilon(z) &= \frac{u_*^3}{\kappa z}
    \end{aligned}
\end{equation}

with $u_* = 0.065\,U_{\mathrm{ref}}$,
$C_\mu = 0.09$, and $\kappa = 0.41$
\cite{MeroneyAWindCanyons}.

\begin{table}[h]
\centering
\caption{Boundary conditions applied to each face of the computational domain.}
\label{tab:bcs}
\begin{tabularx}{\linewidth}{lX}
\hline
\textbf{Boundary} & \textbf{Condition} \\
\hline
Inlet & Power-law velocity profile\\
Ground and building walls & No-slip \\
Top boundary & Zero-shear \\
Outlet & Pressure outlet with zero gauge static pressure \\
\hline
\end{tabularx}
\end{table}

\subsection{Pollutant source and reporting metrics}

\begin{figure}[!htbp]
    \centering
    \includegraphics[width=\linewidth]{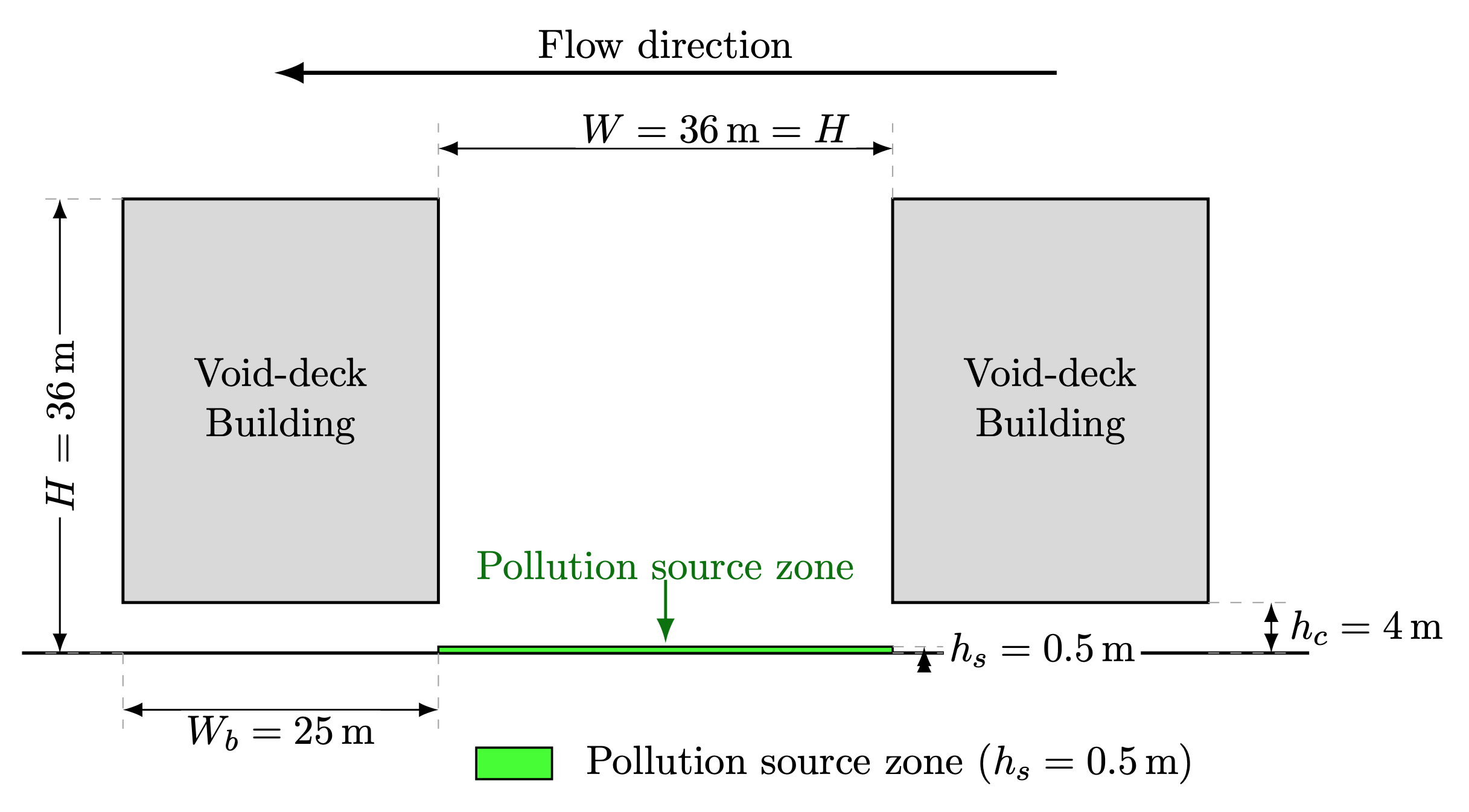}
    \caption{Pollution source representation}
    \label{fig:pollution-source}
\end{figure}

Traffic emissions are represented in each canyon by a volumetric $\mathrm{NO_2}$ source occupying a $0.5\,\mathrm{m}$-high zone spanning the full canyon width at street level (Figure~\ref{fig:pollution-source}), with source density $S_{\mathrm{NO_2}} = 10^{-6}\,{kg\,m^{-3}\,s^{-1}}$. Pollutant dispersion is evaluated using the area-weighted average $\mathrm{NO_2}$ mass fraction in each canyon to characterize accumulation along the canyon array. Dimensionless concentration $K$ is also used to compare the results with experimental measurements by Meroney et al.~\cite{MeroneyAWindCanyons} and also to examine the effect of the reference wind velocity. It is defined as
\begin{equation}
K = \frac{\rho Y U_{\mathrm{ref}} z_{\mathrm{ref}} L}{Q_s},
\end{equation}
where $L$ is the pollutant source length and $Q_s$ the mass emission rate from each source.

\subsection{Numerical setup, mesh, and verification}
\label{sec:verification}

The pressure-based coupled algorithm was used for pressure--velocity coupling, with second-order spatial discretization for momentum, turbulence, and species, and a least-squares cell-based gradient scheme. Simulations were considered converged once scaled residuals fell below $10^{-6}$ for all monitored variables and canyon-averaged mass fractions stabilized.

A hybrid mesh was used, with a structured orthogonal grid within the canyons and unstructured triangular elements elsewhere. Grid independence was assessed across four refinements, from 477,854 to 7,437,735 elements. The selected mesh, containing 2,373,800 elements, produces an array-averaged pollutant concentration that differs by only 1.9\% from the finest mesh tested. This small deviation, combined with the lower computational cost, supports its selection for the remaining simulations. The complete grid-sensitivity results are provided in the Supplementary Material.

Additional studies were conducted to examine the sensitivity of the numerical results to the length of the canyon array (five- versus seven-building configurations) and variations in the pollutant emission rate. The linearity of the species transport model and the superposition of contributions from individual pollutant sources were also investigated. The corresponding results are provided in the Supplementary Material.

\subsection{Validation}
\label{sec:validation}

The numerical framework was validated against the wind-tunnel measurements of Meroney et al.~\cite{MeroneyAWindCanyons}, a widely used benchmark for street-canyon pollutant dispersion. The validation case reproduces the experimental geometry and inlet conditions, with the dimensionless concentration $K$ compared against measurements along the leeward and windward canyon walls at three heights ($H/6$, $H/3$, $2H/3$) for the leeward wall and four heights for the windward wall ($H/6$, $H/3$, $2H/3$, $29H/30$). The model reproduces the general vertical trend observed experimentally, with a mean absolute percentage error of 11.1\% across all measurement points (Table~\ref{tab:cfd_meroney_comparison}).

The validation case uses $Sc_t = 0.3$, following the value established for isolated-canyon configurations in the literature, whereas all multi-canyon production runs reported in Section~\ref{sec:results} use $Sc_t = 0.7$. This difference reflects distinct recommendations for isolated versus multiple-canyon geometries~\cite{Tominaga2007TurbulentSchmidt} rather than an attempt to validate and predict under identical scalar-transport settings. Since the reported concentration magnitudes are sensitive to $Sc_t$ (Section~\ref{sec:sc-results}), the validation should be read as supporting the framework's ability to reproduce the qualitative concentration distribution rather than as an accuracy bound on the specific magnitudes reported for the multi-canyon cases.

\begin{table}[!htbp]
    \centering
    \caption{Comparison between the CFD predictions and the experimental data
    of Meroney et al. (1996) at the leeward and windward walls.}
    \label{tab:cfd_meroney_comparison}
    \begin{tabular}{llcccc}
        \hline
        \textbf{Wall} & \textbf{$y/H$} & \textbf{CFD} & \textbf{Meroney et al. (1996)}
        & \textbf{$\Delta$} & \textbf{Absolute error (\%)} \\
        \hline
        \multirow{4}{*}{Leeward}
        & 0.167 & 74.5 & 75   & $-0.5$  &  0.67 \\
        & 0.333 & 66.3 & 63.5 & $+2.8$  &  4.41 \\
        & 0.667 & 54.1 & 48.0 & $+6.1$  & 12.71 \\
        \hline
        \multirow{4}{*}{Windward}
        & 0.167 & 14.3 & 14.0 & $+0.3$ &  2.14 \\
        & 0.333 & 13.5 & 15.0 & $-1.5$ & 10.00 \\
        & 0.667 & 11.4 & 14.0 & $-2.6$ & 18.57 \\
        & 0.967 &  8.5 & 12.0 & $-3.5$ & 29.17 \\
        \hline
    \end{tabular}
    \vspace{0.2cm}
    
    \footnotesize
    $\Delta = K_{\mathrm{CFD}}-K_{\mathrm{Exp}}$, \qquad
    Absolute error =
    $\left|
    \dfrac{K_{\mathrm{CFD}}-K_{\mathrm{Exp}}}
          {K_{\mathrm{Exp}}}
    \right|\times 100$.
\end{table}
\FloatBarrier
\section{Results and Discussion}
\label{sec:results}
\subsection{Base-case flow structure}

\begin{figure}[h]
    \centering
    \includegraphics[width=\linewidth]{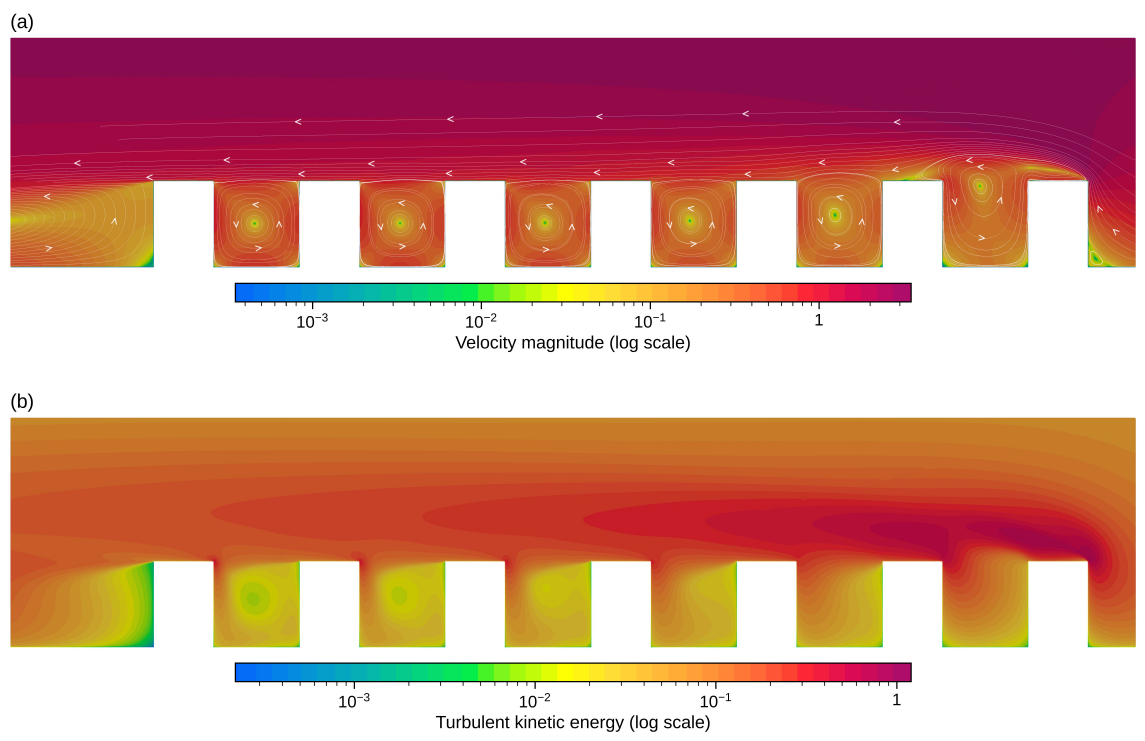}
    \caption{Grounded Buildings: Velocity + TKE}
    \label{fig:groundedtke-velocity}
\end{figure}

At the baseline aspect ratio ($AR=1$), the grounded-building configuration develops a single vortex in every canyon as shown in Figure~\ref{fig:groundedtke-velocity}\textcolor{blue}{(a)}, driven by the momentum of the above-roof flow. As reported by Vasudevan et al. ~\cite{Vasudevan2025WindDeflectors}, a similar one-vortex structure is obtained for a single canyon as shown in Figure~\ref{fig:vasudevan}, where the windward wall is the right wall.

\begin{figure}[h]
    \centering
    \includegraphics[width=\linewidth]{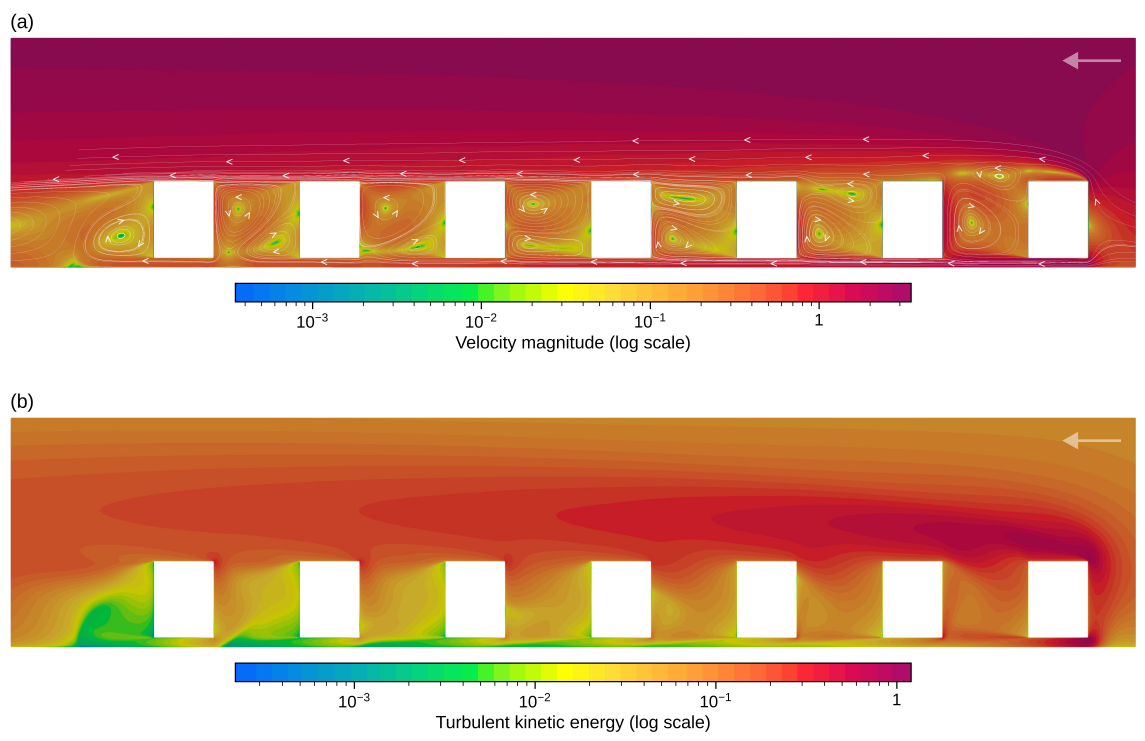}
    \caption{Void Decks: TKE + Velocity contours}
    \label{fig:vd_tke+velocity}
\end{figure}
The void-deck configuration instead, develops two counter-rotating vortices as shown in Figure~\ref{fig:vd_tke+velocity}\textcolor{blue}{(a)}. The upper vortex is induced by the flow above the roof, while the lower vortex is produced due to the flow below buildings in the void decks. Furthermore, Chew and Norford~\cite{ChewPedestrian-levelDecks} results further confirm the one-vortex structure of the ground buildings (See Figure~\ref{fig:norford}\textcolor{blue}{(a)}), and present the two counter-rotating vortices produced by introducing void decks, as shown in Figure~\ref{fig:norford}\textcolor{blue}{(b)}, which confirm the flow field found in this work.
For both grounded and void-deck configurations, the flow structure in the first canyon differs from that in the downstream canyons due to the influence of the incoming flow. In the void-deck configuration, this difference is particularly evident in the upper vortex, which has not yet fully developed within the first canyon, while the lower vortex is already present.
\begin{figure}[!htbp]
    \centering
    \includegraphics[
        width=0.4\linewidth,
        height=0.55\textheight,
        keepaspectratio
    ]{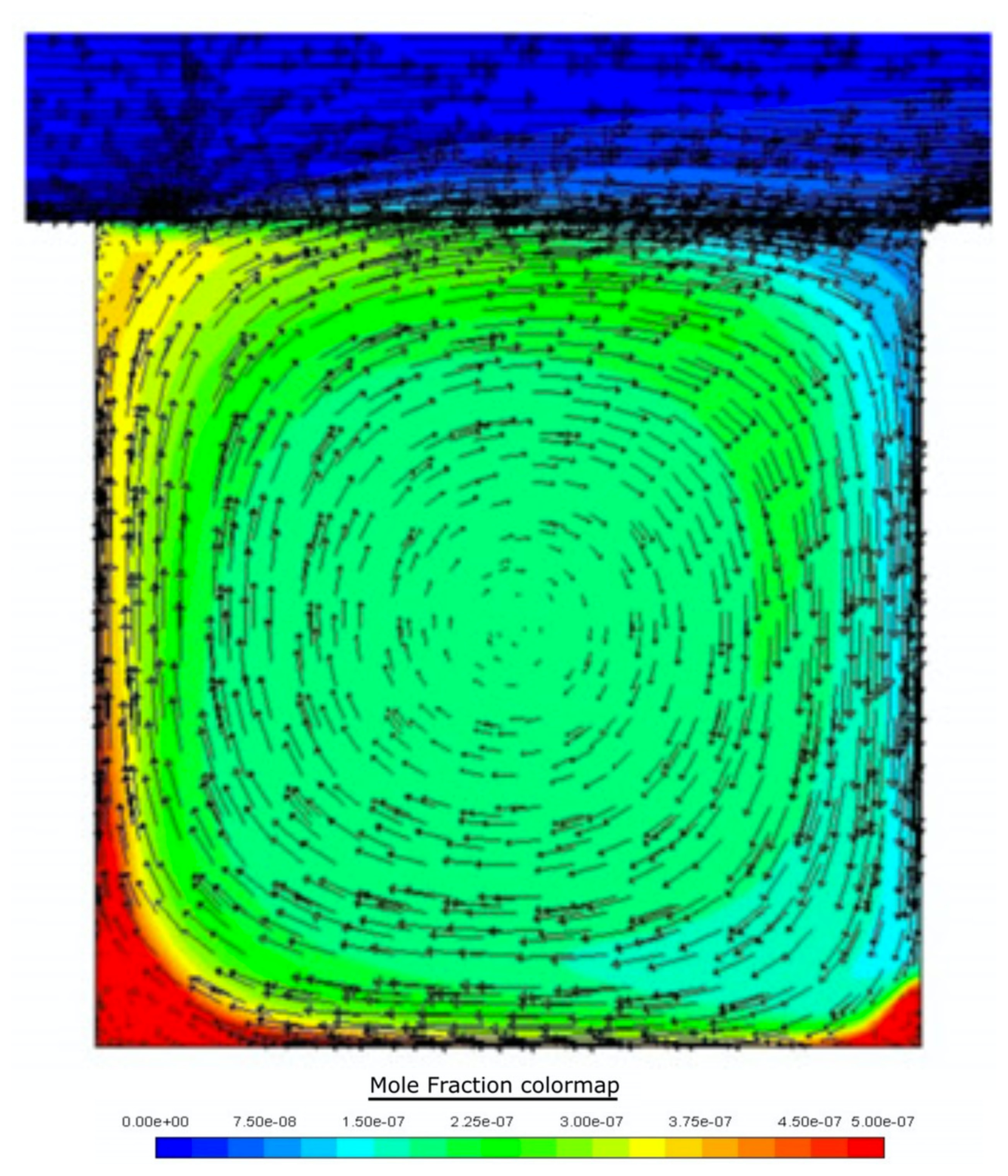}
    \caption{Flow field and pollutant concentration according to Vasudevan et al.~\cite{Vasudevan2025WindDeflectors}.}
    \label{fig:vasudevan}
\end{figure}
\begin{figure}[!htbp]
    \centering
    \includegraphics[
        width=1\linewidth,
        height=0.55\textheight,
        keepaspectratio
    ]{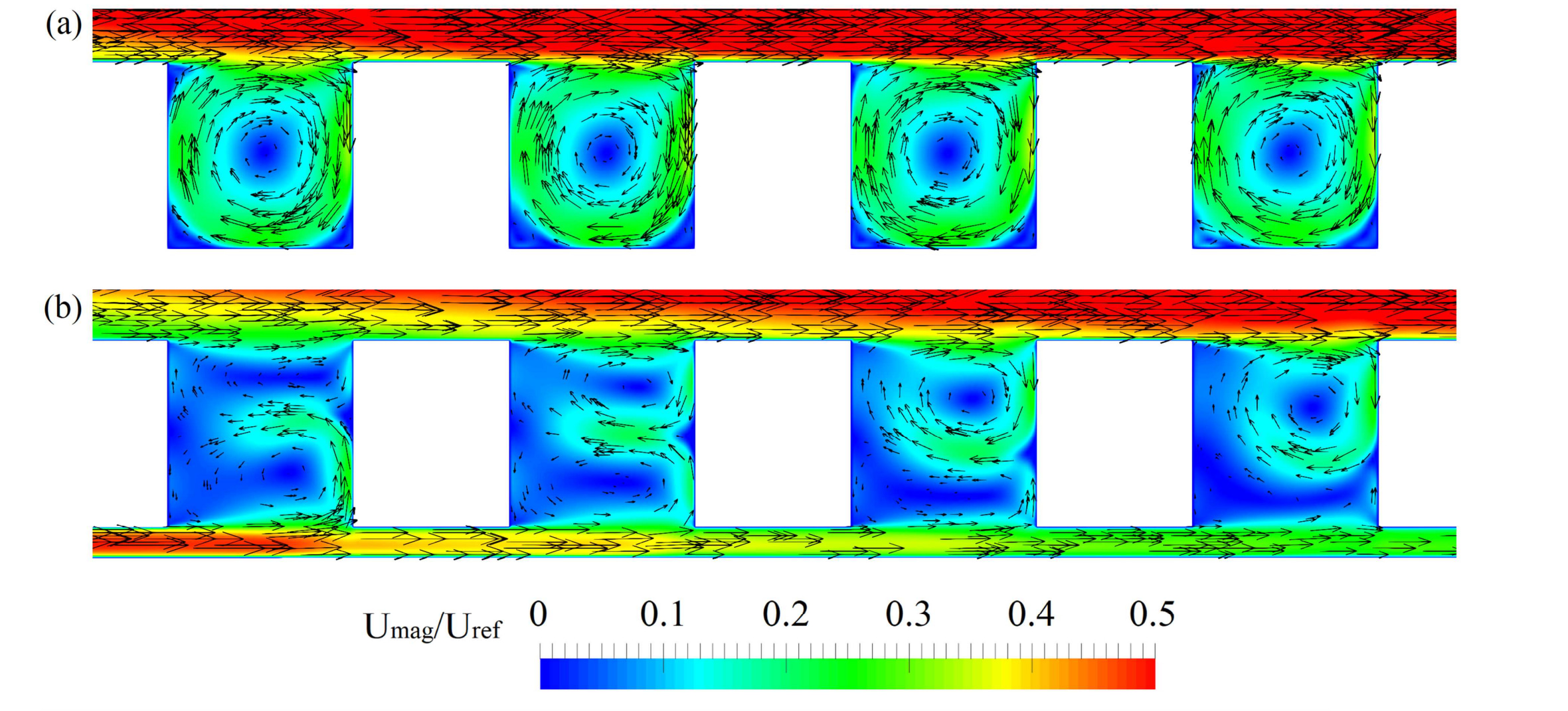}
    \caption{Flow field according to Chew and Norford~\cite{ChewPedestrian-levelDecks}.}
    \label{fig:norford}
\end{figure}

The velocity contours shown in Figure~\ref{fig:groundedtke-velocity}\textcolor{blue}{(a)} show fast flow above the roofs, and much slower flow inside the canyons. The streamlines form recirculating vortices in the canyons. These vortices move air around locally, but the low speeds within them suggest that the canyon air is less directly flushed than the air above the roofs.
The Turbulent Kinetic Energy (TKE) plot (Figure~\ref{fig:groundedtke-velocity}\textcolor{blue}{(b)}) shows its strongest values mainly above the buildings, near the roof-level shear layer. This is where the fast over-roof flow interacts with slower canyon air. TKE is lower within the canyon vortex cores, so turbulent mixing there is weaker than near the roofs.

Whereas for the void-deck case (Figure~\ref{fig:vd_tke+velocity}), For the void-deck configuration (Figure 1.5), the ground-level openings provide a continuous pathway for airflow beneath the buildings. The velocity contours show relatively high velocities through the upstream openings, followed by a progressive reduction in flow speed beneath successive buildings. This weakening of the near-ground through-flow is also reflected in the streamline patterns, where the lower, opening-driven vortices become smaller and less prominent in the downstream canyons. These observations suggest that the flow progressively loses momentum as it travels through the building array, reducing its ability to sustain the same circulation patterns farther downstream.
The TKE contours in Figure~\ref{fig:vd_tke+velocity}\textcolor{blue}{(b)} show relatively high values above the rooftops and near the ground-level openings, particularly in the upstream part of the array. As the flow progresses downstream, the TKE generally decreases, indicating a reduction in turbulent activity. This trend accompanies the gradual weakening of the near-ground through-flow observed in the velocity contours. Together, these observations suggest that both the mean flow and the turbulent fluctuations become weaker along the building array.

The progressive weakening of the near-ground flow may also affect pollutant dispersion, as lower flow velocities could reduce the ability of the airflow to carry pollutants out of the canyons. The following section examines the resulting pollutant concentration distributions along the array.

\subsection{Pollutant concentration fields}
\begin{figure}
    \centering
    \includegraphics[width=\linewidth]{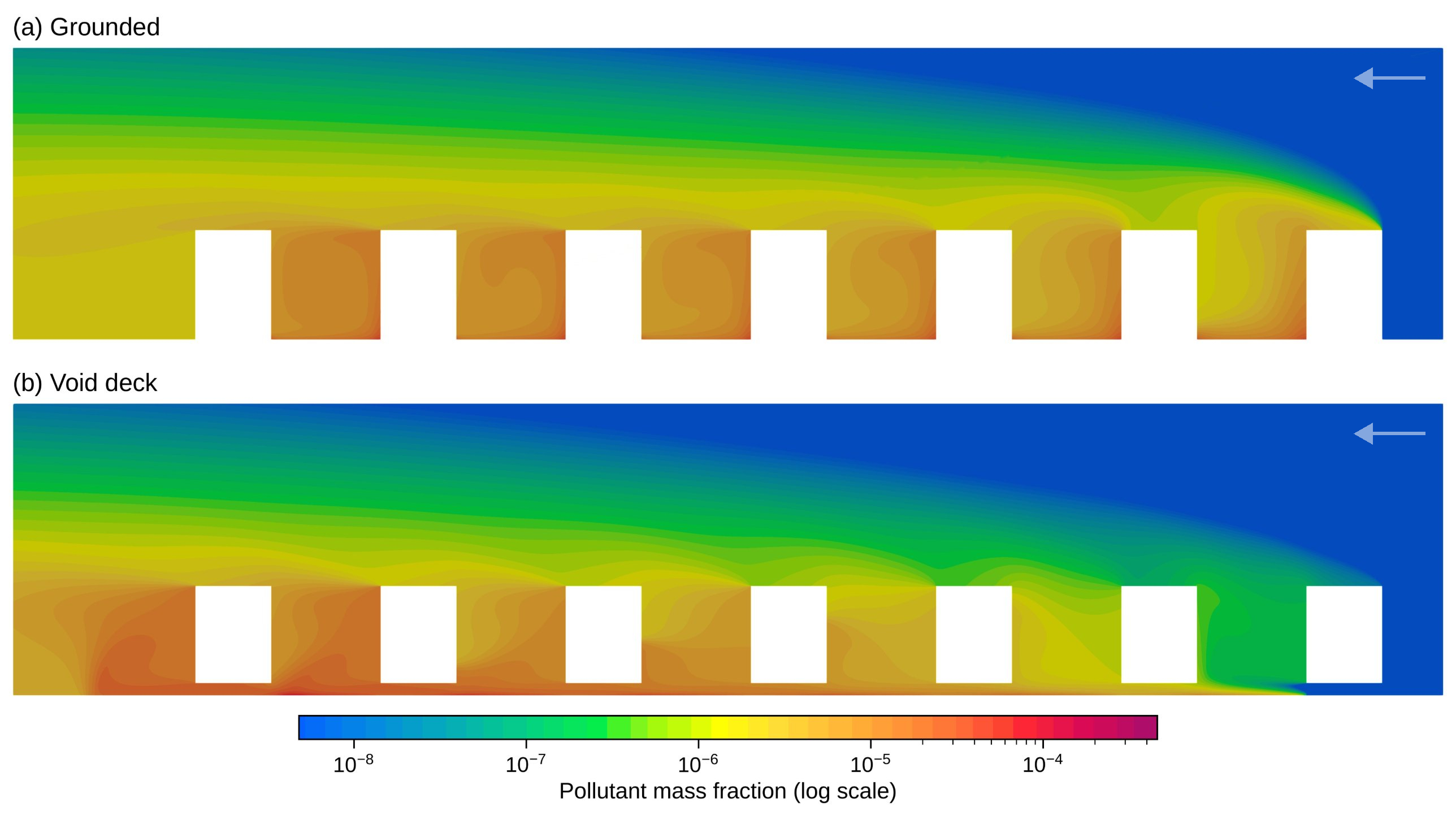}
    \caption{mass fraction in the grounded-building configuration}
    \label{fig:massfractions-comparison}
\end{figure}

Figure~\ref{fig:massfractions-comparison} presents the pollutant mass fraction contours for both grounded and void-deck building configurations, while Table~\ref{tab:ground-vd-ar1} provides the corresponding canyon-averaged values.

Across the entire array, the void-deck configuration has a lower average mass fraction of $5.660 \times 10^{-6}$, compared with $6.664 \times 10^{-6}$ for grounded buildings. However, this overall reduction does not reflect the pollutant distribution within individual canyons. In the void-deck configuration, pollutant concentration increases considerably toward the downstream end of the array, with the sixth canyon reaching a mass fraction approximately 46 times higher than that of the first canyon. This accumulation is largely associated with the ground-level openings, which allow the flow to transport pollutants from upstream canyons into those farther downstream.

\begin{table}[!htbp]
\centering
\caption{Comparison of the canyon-averaged mass fraction ($Y_\mathrm{pollutant}\cdot10^6$) between the grounded-building and void-deck configurations at $AR=1$.}
\label{tab:ground-vd-ar1}

\renewcommand{\arraystretch}{1.3}
\setlength{\tabcolsep}{10pt}

\begin{tabular}{c c c}
\hline
\textbf{Canyon} &
\textbf{Grounded buildings} &
\textbf{Void-deck} \\
\hline

1 &  4.139 & 0.311 \\
2 &  5.352 & 1.544 \\
3 &  6.054 & 3.551 \\
4 &  7.093 & 5.978 \\
5 &  8.117 & 8.239 \\
6 &  9.225 & 14.346 \\

\hline
\textbf{All} & \textbf{6.664} & \textbf{5.660} \\
\hline

\end{tabular}
\end{table}

To further investigate downstream pollutant accumulation, each pollutant source was examined individually by activating one source at a time while keeping the remaining sources inactive. The resulting pollutant mass fraction was then evaluated in all six canyons to determine how far pollutants from each source are transported along the array. This approach allows us to quantify the contribution of each source to the pollutant concentration in its own canyon and in the downstream canyons.

Figures \ref{fig:grounded-source-attribution-ar1} and
\ref{fig:source-attribution-ar1} present the contributions of the individual pollutant sources to the canyon-averaged mass fraction in the grounded and void-deck configurations, respectively. Each bar represents the total pollutant mass fraction in a given canyon, with the colored segments indicating the contributions from the individual sources.
For grounded buildings, the largest contribution in each canyon comes from its own pollutant source, indicating that most of the pollution remains within the canyon where it is emitted. In contrast, the void-deck configuration shows a greater influence of pollutants transported from upstream canyons. For example, approximately 92\% of the pollutant mass fraction in the fifth void-deck canyon originates from upstream sources, while this contribution reaches around 90\% in the sixth canyon. For grounded buildings, the corresponding contributions are considerably lower, accounting for approximately 22\% and 23\%, respectively.
These results highlight the role of void-deck openings in connecting consecutive canyons and facilitating pollutant transport between them. While this connectivity can reduce pollutant concentrations in upstream canyons, it can also increase the pollution burden farther downstream. Therefore, the benefits of void decks are not necessarily distributed uniformly across the street, as improved pollutant removal from one canyon may be accompanied by higher pollutant concentrations in another.

\begin{figure}[!htbp]
    \centering
    \begin{tikzpicture}
        \begin{axis}[
            ybar stacked,
            bar width=0.62,
            x=0.115\textwidth,
            height=0.55\textwidth,
            axis lines*=left,
            axis line style={black!70, line width=0.6pt},
            tick style={black!70, line width=0.6pt},
            tick align=outside,
            major tick length=3pt,
            xtick=data,
            xtick style={draw=none},
            xticklabels={C1,C2,C3,C4,C5,C6},
            xticklabel style={font=\small, yshift=-1pt},
            yticklabel style={font=\small,
                /pgf/number format/fixed,
                /pgf/number format/precision=0},
            ymin=0, ymax=10.5,
            ytick={0,2,...,10},
            minor y tick num=1,
            enlarge x limits=0.10,
            ymajorgrids=true,
            major grid style={black!12, line width=0.4pt},
            axis on top=false,
            xlabel={Receptor canyon},
            ylabel={Canyon-averaged pollutant mass fraction},
            label style={font=\small},
            xlabel style={yshift=-2pt},
            legend style={
                at={(0.5,1.03)}, anchor=south,
                legend columns=7,              
                draw=none, fill=none,
                font=\footnotesize,
                /tikz/every even column/.append style={column sep=7pt},
            },
            legend image code/.code={
                \draw[#1, draw=none] (0cm,-0.11cm) rectangle (0.32cm,0.11cm);
            },
            legend cell align=left,
            every axis plot/.append style={draw=white, line width=0.7pt},
        ]

        \addplot[fill=ps1] coordinates {(1,4.136) (2,0.557) (3,0.398) (4,0.322) (5,0.277) (6,0.246)};
        \addplot[fill=ps2] coordinates {(1,0.002) (2,4.795) (3,0.637) (4,0.433) (5,0.344) (6,0.292)};
        \addplot[fill=ps3] coordinates {(1,0)     (2,0)     (3,5.019) (4,0.668) (5,0.450) (6,0.355)};
        \addplot[fill=ps4] coordinates {(1,0)     (2,0)     (3,0)     (4,5.671) (5,0.706) (6,0.466)};
        \addplot[fill=ps5] coordinates {(1,0)     (2,0)     (3,0)     (4,0)     (5,6.341) (6,0.755)};
        \addplot[fill=ps6] coordinates {(1,0)     (2,0)     (3,0)     (4,0)     (5,0)     (6,7.113)};

        \addlegendimage{legend image code/.code={
            \draw[local outline, line width=1.2pt] (0cm,-0.11cm) rectangle (0.32cm,0.11cm);}}

        \localoutline{1}{0}{4.136}
        \localoutline{2}{0.557}{4.795}
        \localoutline{3}{0.398+0.637}{5.019}
        \localoutline{4}{0.322+0.433+0.668}{5.671}
        \localoutline{5}{0.277+0.344+0.450+0.706}{6.341}
        \localoutline{6}{0.246+0.292+0.355+0.466+0.755}{7.113}

        \foreach \x/\t in {1/4.14, 2/5.35, 3/6.05, 4/7.09, 5/8.12, 6/9.23}{
            \edef\tmp{\noexpand\node[font=\noexpand\footnotesize\noexpand\bfseries,
                text=black!75, anchor=south, inner sep=2pt]
                at (axis cs:\x,\t) {\t};}
            \tmp
        }

        \legend{Source 1, Source 2, Source 3, Source 4, Source 5, Source 6, Local source}
        \end{axis}

        \foreach \i in {1,...,6}{
            \draw[local outline]
                ([xshift=0.5*\locallw,  yshift=0.5*\locallw]  local\i-sw) rectangle
                ([xshift=-0.5*\locallw, yshift=-0.5*\locallw] local\i-ne);
        }
    \end{tikzpicture}

    \caption{Contributions of the individual pollutant sources to the canyon-averaged
    pollutant mass fraction in the \textbf{grounded} buildings configuration with $AR=1$.
    \textit{Numbers above the bars give the total mass fraction in each receptor canyon.
    The outlined segment in each bar is the contribution from the pollutant source
    located within that canyon (local source).}}
    \label{fig:grounded-source-attribution-ar1}
\end{figure}
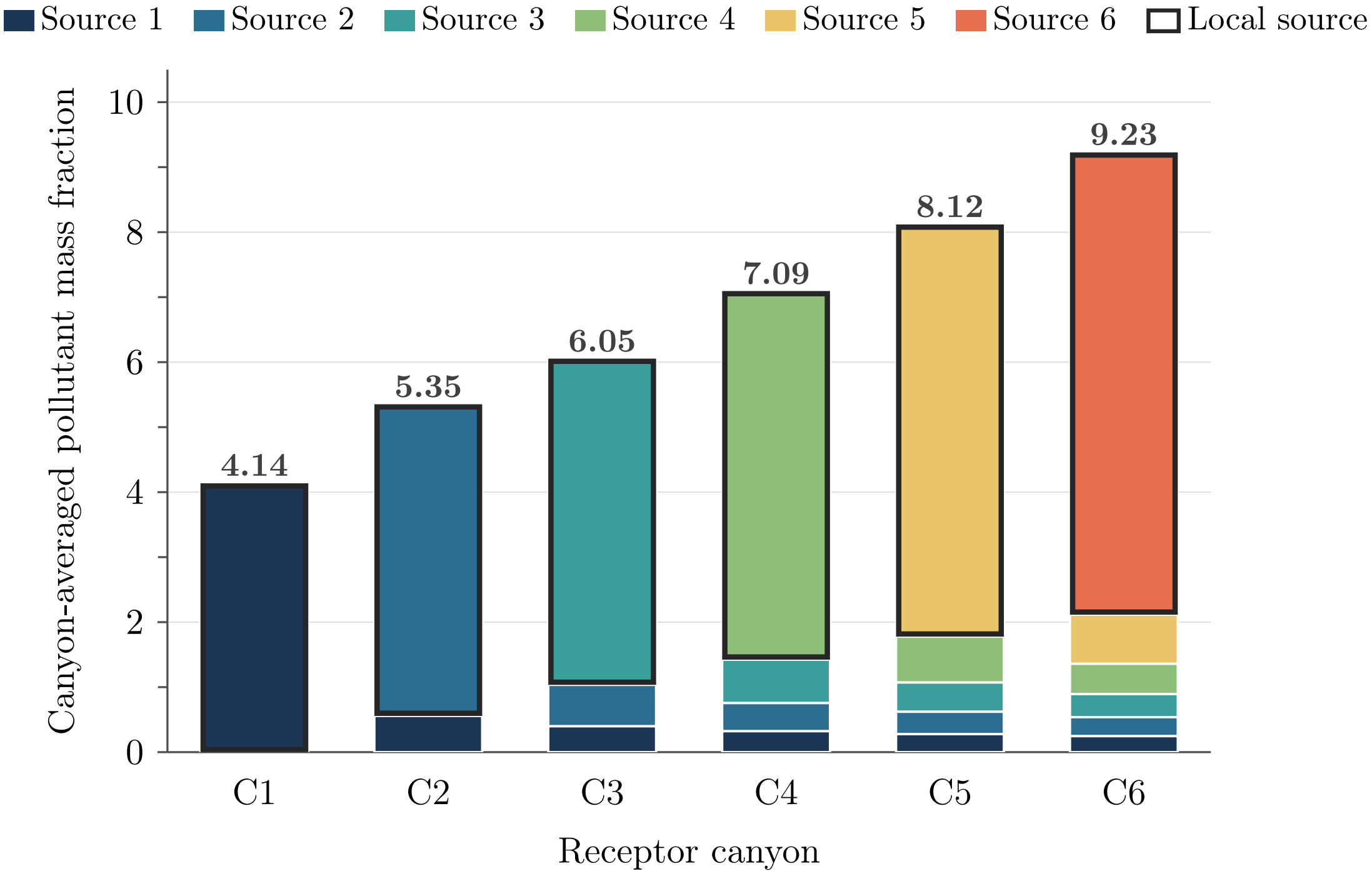

\begin{figure}[!htbp]
    \centering
    \begin{tikzpicture}
        \begin{axis}[
            ybar stacked,
            bar width=0.62,
            x=0.115\textwidth,
            height=0.55\textwidth,
            axis lines*=left,
            axis line style={black!70, line width=0.6pt},
            tick style={black!70, line width=0.6pt},
            tick align=outside,
            major tick length=3pt,
            xtick=data,
            xtick style={draw=none},
            xticklabels={C1,C2,C3,C4,C5,C6},
            xticklabel style={font=\small, yshift=-1pt},
            yticklabel style={font=\small,
                /pgf/number format/fixed,
                /pgf/number format/precision=0},
            ymin=0, ymax=16,
            ytick={0,4,...,16},
            minor y tick num=1,
            enlarge x limits=0.10,
            ymajorgrids=true,
            major grid style={black!12, line width=0.4pt},
            axis on top=false,
            xlabel={Receptor canyon},
            ylabel={Canyon-averaged pollutant mass fraction},
            label style={font=\small},
            xlabel style={yshift=-2pt},
            legend style={
                at={(0.5,1.03)}, anchor=south,
                legend columns=7,              
                draw=none, fill=none,
                font=\footnotesize,
                /tikz/every even column/.append style={column sep=7pt},
            },
            legend image code/.code={
                \draw[#1, draw=none] (0cm,-0.11cm) rectangle (0.32cm,0.11cm);
            },
            legend cell align=left,
            every axis plot/.append style={draw=white, line width=0.7pt},
        ]

        \addplot[fill=ps1] coordinates {(1,0.311) (2,1.273) (3,1.458) (4,1.337) (5,1.147) (6,1.235)};
        \addplot[fill=ps2] coordinates {(1,0)     (2,0.271) (3,1.719) (4,1.922) (5,1.666) (6,1.810)};
        \addplot[fill=ps3] coordinates {(1,0)     (2,0)     (3,0.374) (4,2.199) (5,2.176) (6,2.420)};
        \addplot[fill=ps4] coordinates {(1,0)     (2,0)     (3,0)     (4,0.521) (5,2.580) (6,3.234)};
        \addplot[fill=ps5] coordinates {(1,0)     (2,0)     (3,0)     (4,0)     (5,0.670) (6,4.241)};
        \addplot[fill=ps6] coordinates {(1,0)     (2,0)     (3,0)     (4,0)     (5,0)     (6,1.407)};

        \addlegendimage{legend image code/.code={
            \draw[local outline, line width=1.2pt] (0cm,-0.11cm) rectangle (0.32cm,0.11cm);}}

        \localoutline{1}{0}{0.311}
        \localoutline{2}{1.273}{0.271}
        \localoutline{3}{1.458+1.719}{0.374}
        \localoutline{4}{1.337+1.922+2.199}{0.521}
        \localoutline{5}{1.147+1.666+2.176+2.580}{0.670}
        \localoutline{6}{1.235+1.810+2.420+3.234+4.241}{1.407}

        \foreach \x/\t in {1/0.31, 2/1.54, 3/3.55, 4/5.98, 5/8.24, 6/14.35}{
            \edef\tmp{\noexpand\node[font=\noexpand\footnotesize\noexpand\bfseries,
                text=black!75, anchor=south, inner sep=2pt]
                at (axis cs:\x,\t) {\t};}
            \tmp
        }

        \legend{Source 1, Source 2, Source 3, Source 4, Source 5, Source 6, Local source}
        \end{axis}

        \foreach \i in {1,...,6}{
            \draw[local outline] (local\i-sw) rectangle (local\i-ne);
        }
    \end{tikzpicture}

    \caption{Contributions of the individual pollutant sources to the canyon-averaged
    pollutant mass fraction in the \textbf{void-deck} configuration with $AR=1$.
    \textit{Numbers above the bars give the total mass fraction in each receptor canyon.
    The outlined segment in each bar is the contribution from the pollutant source
    located within that canyon (local source).}}
    \label{fig:source-attribution-ar1}
\end{figure}
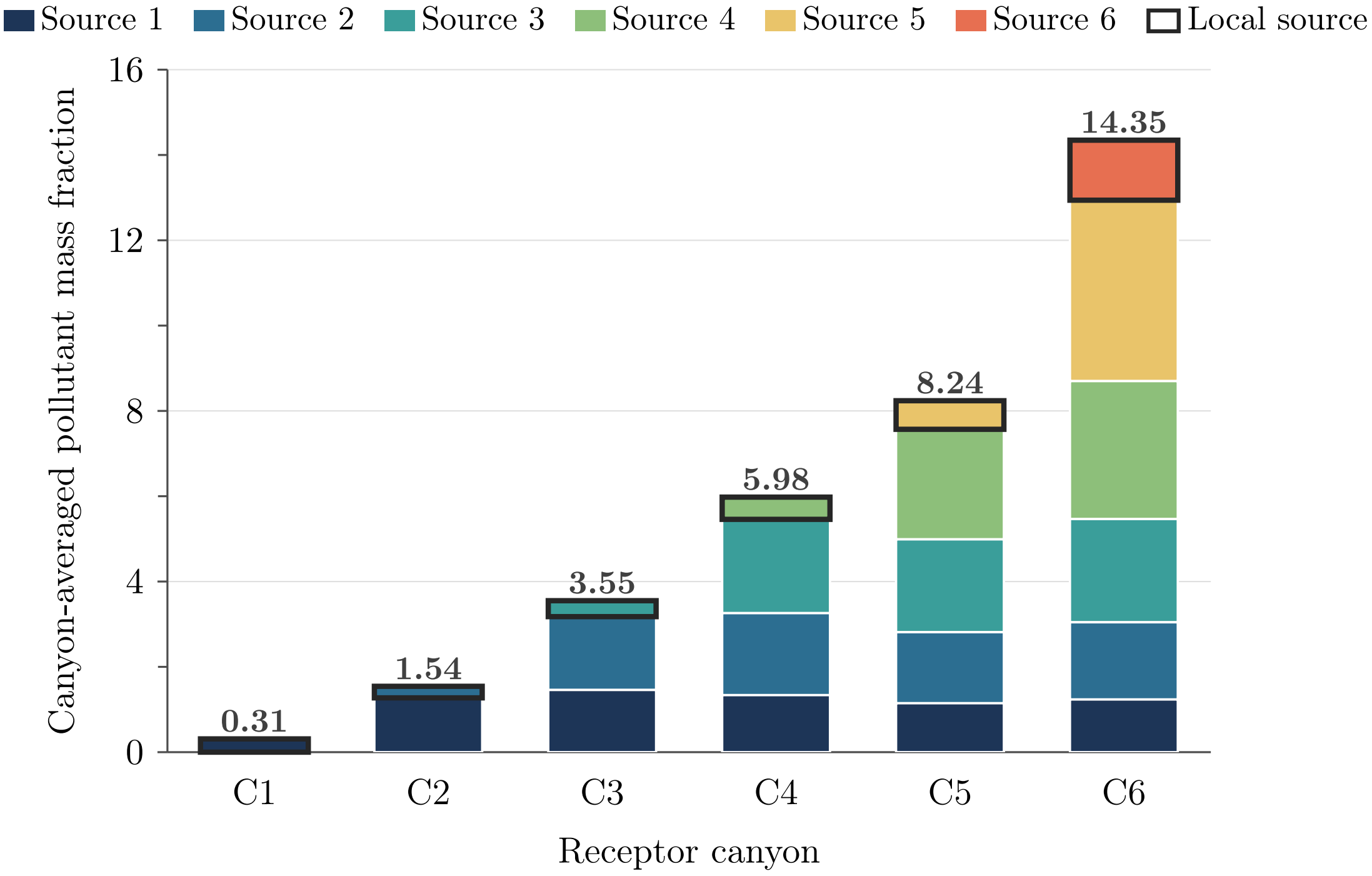
\FloatBarrier
\subsection{Effect of the aspect ratio}
\label{sec:ar-results}
The influence of canyon aspect ratio on airflow and pollutant dispersion was investigated for three configurations with aspect ratios of 0.5, 1, and 2, corresponding to building heights of 18, 36, and 72 $m$, respectively. In all cases, the canyon width and void-deck clearance were maintained constant at 36 and 4 $m$. The investigation considers both grounded and void-deck buildings. The objective is to examine how increasing canyon depth modifies the flow structures and pollutant distribution in consecutive street canyons and, consequently, the effectiveness of void-deck buildings relative to conventional grounded buildings.\\

\begin{figure}[h]
    \centering
    \includegraphics[width=\linewidth]{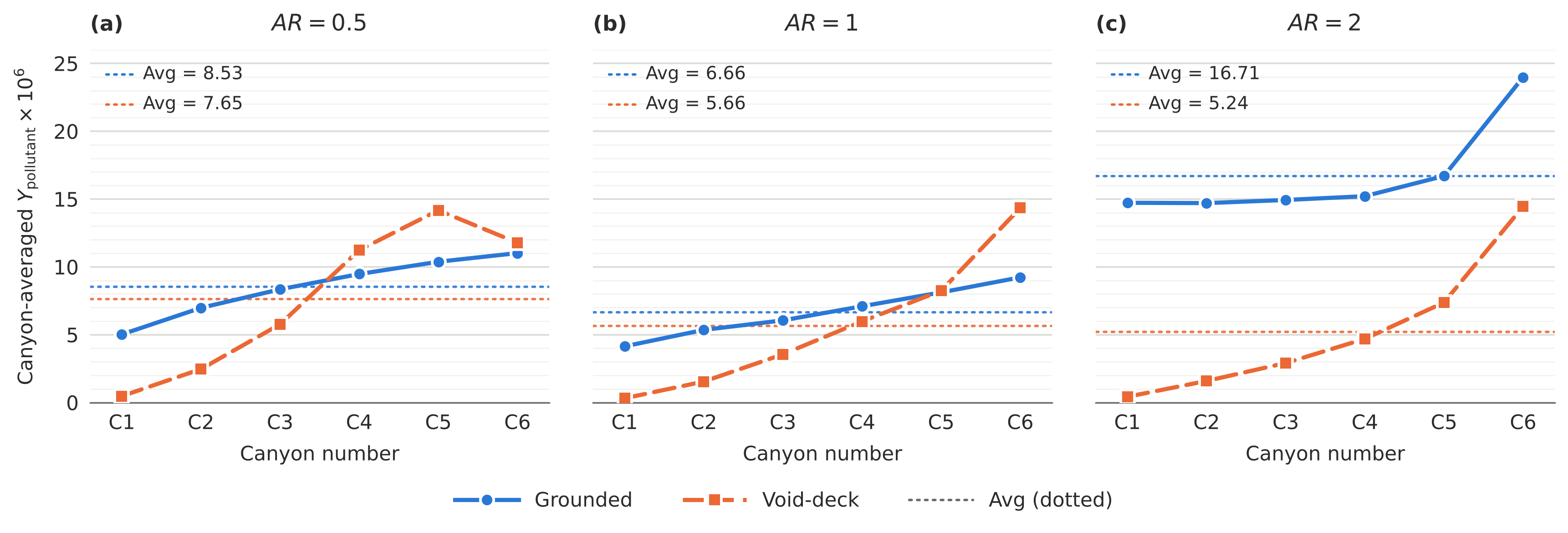}
    \caption{Comparison of canyon-averaged pollutant mass
fraction for grounded and void-deck building configurations
at three aspect ratios: (a) $AR=0.5$,
(b) $AR=1$, and (c) $AR=2$,
with $U_{\mathrm{ref}}=2\,\mathrm{m/s}$.}
    \label{fig:ar-comparisondata}
\end{figure}

For this purpose, Figure~\ref{fig:ar-comparisondata} compares the canyon-averaged pollutant mass fraction for grounded and void-deck configurations at $AR=0.5$, $1$, and $2$. The comparison allows to assess the influence of building configuration and aspect ratio on pollutant accumulation across consecutive canyons.
Compared with grounded buildings, void decks reduce the average pollutant mass fraction by 10\% at $AR = 0.5$, 15\% at $AR = 1$, and 69\% at $AR = 2$.

\begin{figure}[h]
    \centering
    \includegraphics[width=1\linewidth]{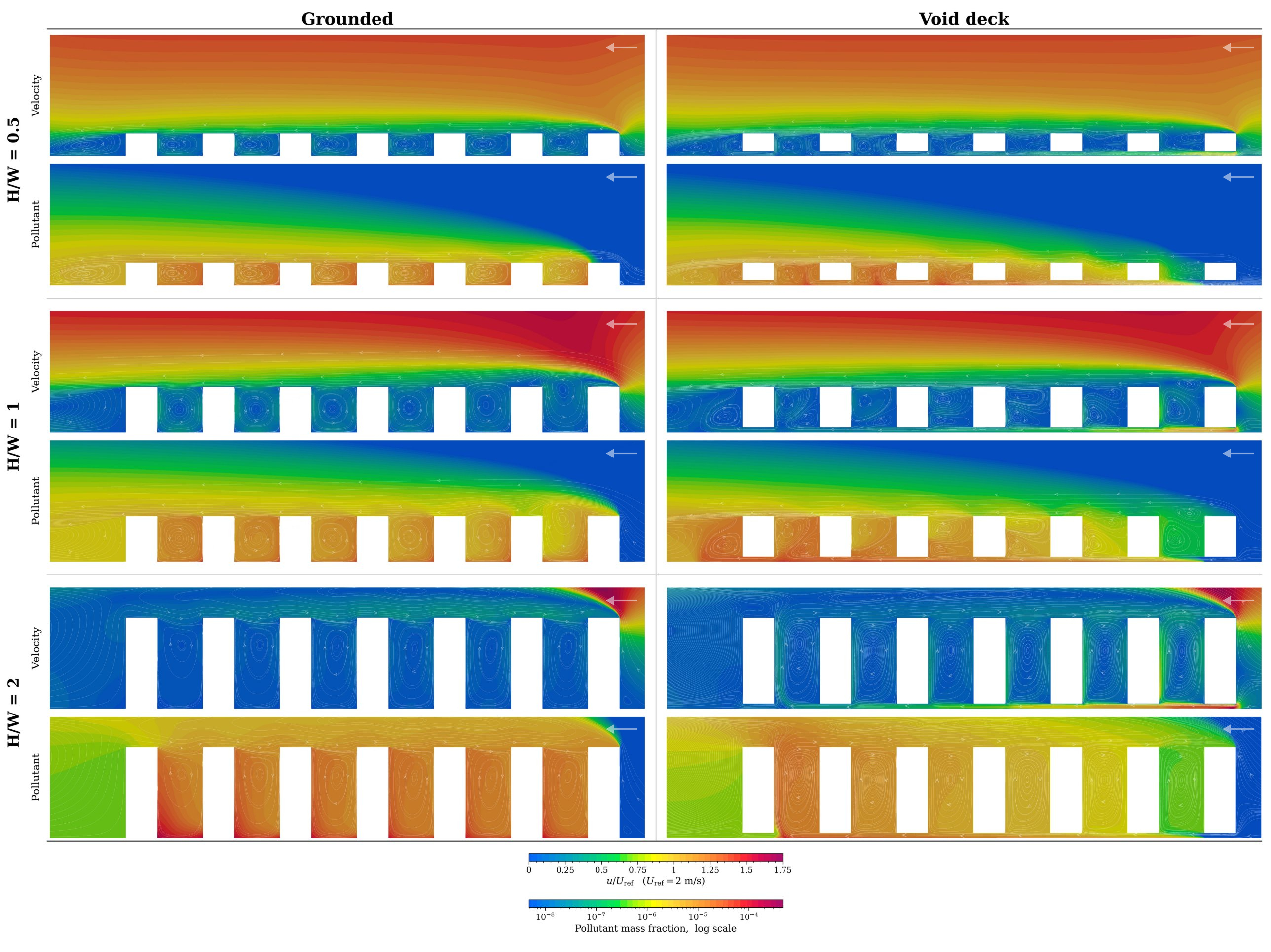}
    \caption{Velocity and mass fraction contours overlaid with streamlines for both ground and void-deck configuration at aspect ratios of 0.5, 1 and 2}
    \label{fig:all-contours}
\end{figure}

\FloatBarrier
The velocity contours and streamlines in Figure~\ref{fig:all-contours} provide further insight into this investigation. In grounded configurations, increasing the aspect ratio transforms the relatively shallow recirculation at $AR = 0.5$ into vertically elongated vortices at $AR = 2$, where low velocities prevail throughout much of the canyon. The corresponding mass fraction fields show considerable pollutant accumulation within these recirculating areas, explaining the high canyon-averaged mass fractions of the grounded configuration at $AR = 2$. Introducing void decks fundamentally changes this flow organization by establishing a continuous near-ground transport pathway between successive canyons, while the recirculation structures above the openings vary with aspect ratio.

The importance of this near-ground flow becomes apparent when examining the streamwise mass fraction distribution in the canyons. Figure~\ref{fig:ar-comparisondata} indicates that at $AR = 0.5$, void-deck buildings reduce canyon-averaged mass fracions relative to grounded buildings only in the first three canyons, whereas at $AR = 1$ the reduction persists through Canyon 4. At $AR = 2$, lower concentrations are maintained throughout the six-canyon array. However, the advantage of void decks generally decreases downstream, consistently with the progressive influence of pollutant transport through void decks. Furthermore, while the void-deck configuration at $AR = 2$ produces lower concentrations than $AR = 1$ in the intermediate downstream canyons, the two configurations reach nearly identical concentrations in the final canyon. Therefore, although void decks provide a greater reduction in pollutant concentration relative to grounded buildings at $AR = 2$, the concentrations within the void-deck configurations themselves do not necessarily decrease in every canyon as the aspect ratio increases.

\FloatBarrier
\FloatBarrier
To further investigate the influence of aspect ratio on pollutant exposure, the area-averaged mass fraction was evaluated within the pedestrian area situated the lower 2 $m$ of each void-deck canyon, as reported in Table~\ref{tab:pedestrian_ar}. The results reveal a non-monotonic dependence on aspect ratio, with array-averaged pedestrian-layer concentrations of 16.17, 19.11, and 14.31 (\(Y_{\mathrm{pollutant}}\times10^6\)) for $AR$ = 0.5, 1, and 2, respectively. At $AR = 0.5$, the concentration increases downstream until Canyon 4, before decreasing toward the end of the array. In contrast, $AR = 1$ and $AR = 2$ exhibit continuous downstream accumulation, with the highest concentrations occurring in Canyon 6. Notably, $AR = 2$ maintains the lowest pedestrian-layer concentration in all six canyons, with an approximately 25\% reduction in the array average relative to $AR = 1$. This improvement is particularly relevant since the void-deck clearance remains fixed at 4 $m$ across the three configurations, suggesting that the surrounding canyon geometry plays an important role in determining pollutant concentrations near the ground. The lower concentrations at $AR = 2$, despite the greater building height, indicate that deeper void-deck canyons do not necessarily experience greater pedestrian-level pollutant exposure. Nevertheless, the continuous increase in concentration toward the downstream end demonstrates that the ground-level connection between successive canyons remains an important pathway for pollutant transport.

These observations highlight the potential of void decks to maintain comparatively lower pedestrian-level concentrations in deeper street canyons, while also emphasizing the limitations imposed by downstream pollutant accumulation. Their effectiveness should therefore be evaluated not only through the average concentration across the array but also through the distribution of pollutants among individual canyons.

\begin{table}[!htbp]
    \centering
    \caption{Pedestrian-layer area-averaged pollutant mass fraction
    within the lower 2 $m$ of each canyon for void-deck
    configurations at different aspect ratios.}
    \label{tab:pedestrian_ar}
    \begin{tabular}{lccc}
        \toprule
        & \multicolumn{3}{c}{$Y_{\mathrm{pollutant}}\times 10^6$} \\
        \cmidrule(lr){2-4}
        Canyon & $AR=0.5$ & $AR=1$ &
        $AR=2$ \\
        \midrule
        C1 & 3.786  & 2.561  & 1.933  \\
        C2 & 9.535  & 7.533  & 5.230  \\
        C3 & 16.240 & 13.900 & 9.439  \\
        C4 & 25.317 & 20.487 & 14.743 \\
        C5 & 23.354 & 29.808 & 21.831 \\
        C6 & 18.786 & 40.397 & 32.698 \\
        \midrule
        \textbf{Array mean} &
        \textbf{16.170} & \textbf{19.114} &
        \textbf{14.312} \\
        \bottomrule
    \end{tabular}
\end{table}

\FloatBarrier
\subsection{Effect of the reference velocity}

\begin{figure}
    \centering
    \includegraphics[width=\linewidth]{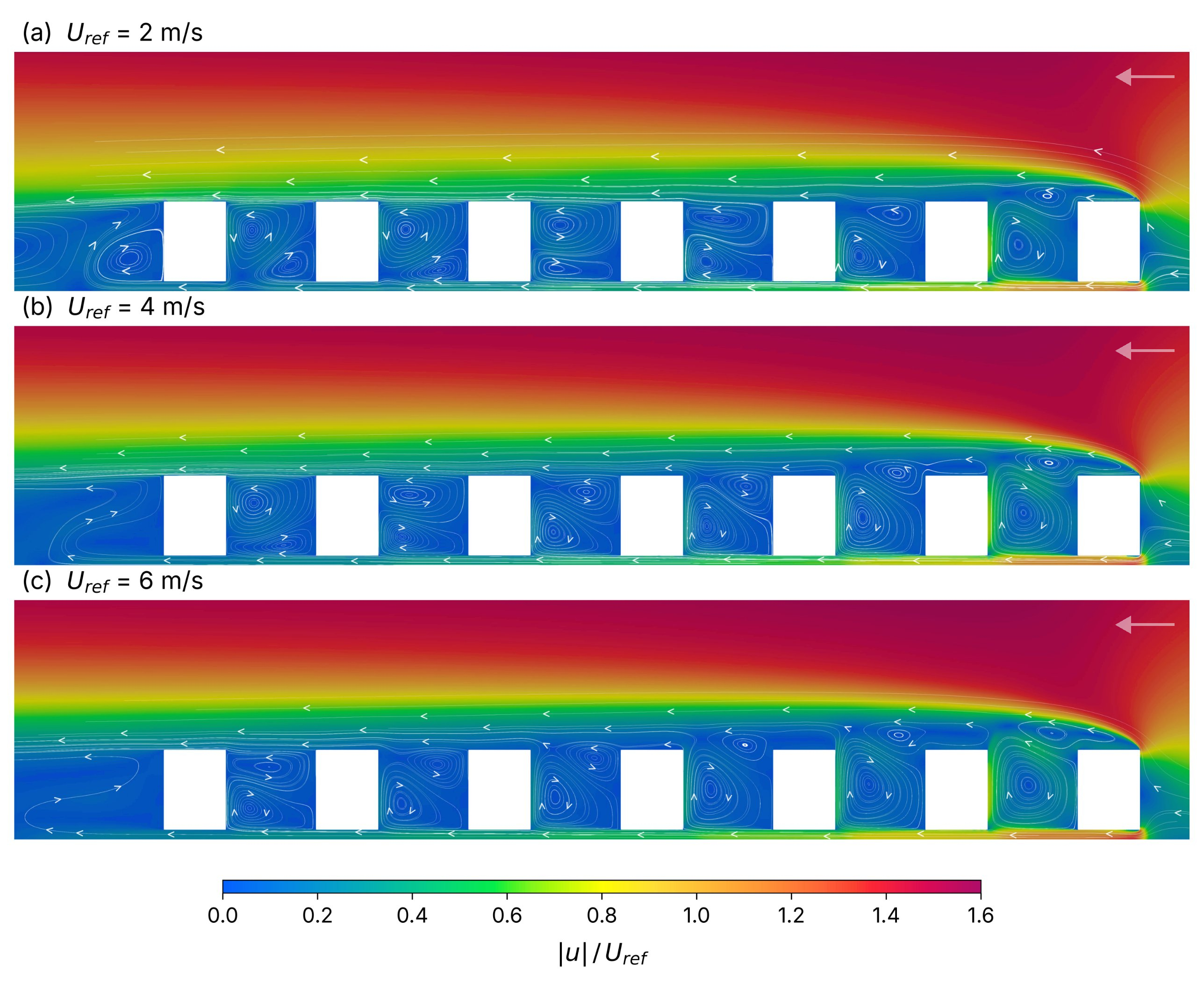}
    \caption{Velocity contours for the void-deck configuration for three different values of the reference velocity}
    \label{fig:refvel_comparison}
\end{figure}

To investigate the influence of the approaching wind velocity on the flow structure within the canyon array, three reference velocities ($U_{\mathrm{ref}} = 2$, $4$, and $6\,m/s$) are considered. Figure~\ref{fig:refvel_comparison} presents the normalized velocity magnitude contours and streamlines for the three reference velocities considered. Overall, a similar flow topology is observed across the three cases, characterized by the formation of two counter-rotating vortices within each canyon. Nevertheless, differences in the size, shape, and location of these vortices become increasingly apparent in the downstream canyons, indicating that the flow structure retains some sensitivity to the reference velocity. Despite these local differences, the normalized velocity magnitude distributions, $|\textbf{u}|/U_\mathrm{ref}$, exhibit broadly similar patterns across the canyon array.

\begin{figure}
    \centering
    \includegraphics[width=\linewidth]{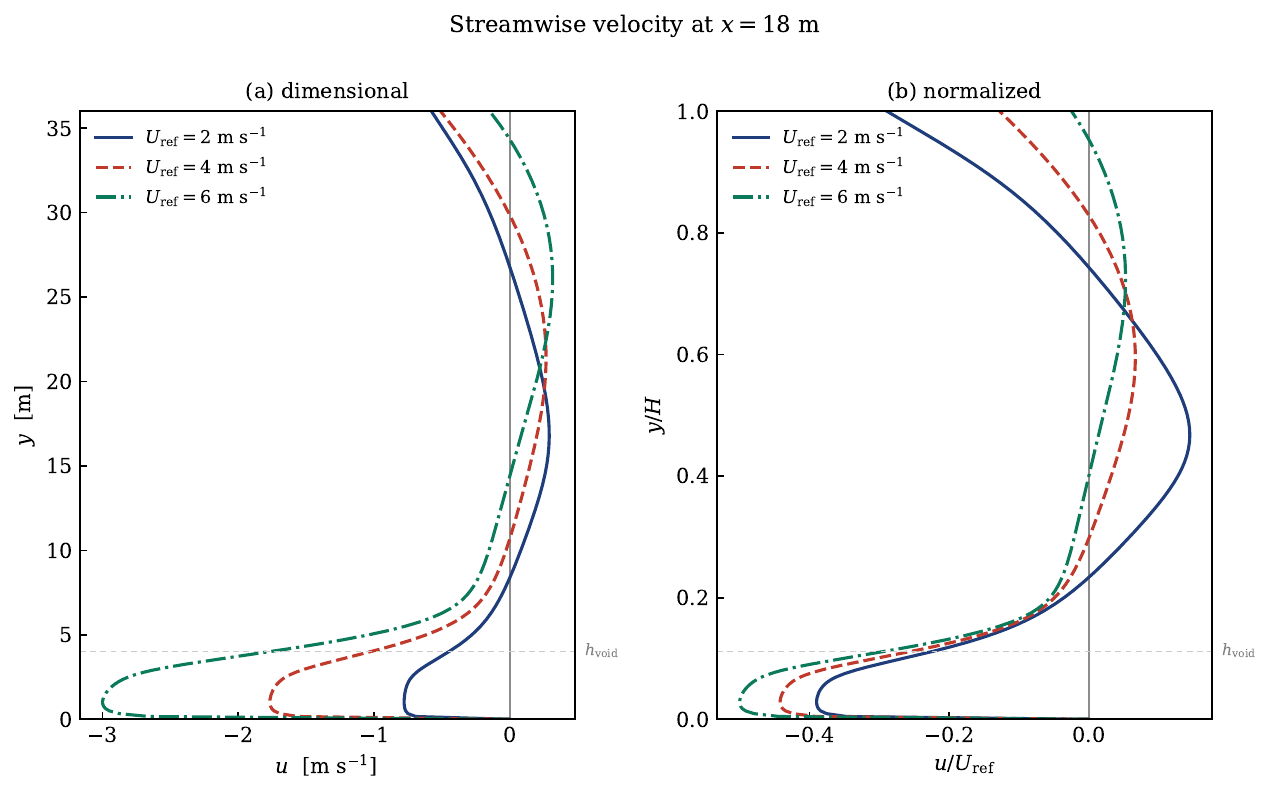}
    \caption{Streamwise velocity comparison for different reference velocities}
    \label{fig:x-velocity-comparison}
\end{figure}

To further quantify the influence of the reference velocity on the flow structure, Figure~\ref{fig:x-velocity-comparison} compares the vertical profiles of the streamwise velocity along the centerline of the fourth canyon. As expected, the dimensional velocity profiles reveal substantial differences in magnitude. However, normalizing the streamwise velocity by the corresponding reference velocity, $(u/U_{\mathrm{ref}}$), considerably reduces these differences and reveals a broadly similar distribution across the three cases. In particular, the profiles corresponding to $U_{\mathrm{ref}}=4$ and $6\,\mathrm{m/s}$ show a closer agreement than either does with the $2\,m/s$ case, especially in the upper part of the canyon. This trend suggests a decreasing sensitivity of the normalized flow structure to further increases in the Reynolds number, with the flow approaching a regime of approximate Reynolds-number independence at higher reference velocities.

\begin{figure}[h]
    \centering
    \includegraphics[width=\linewidth]{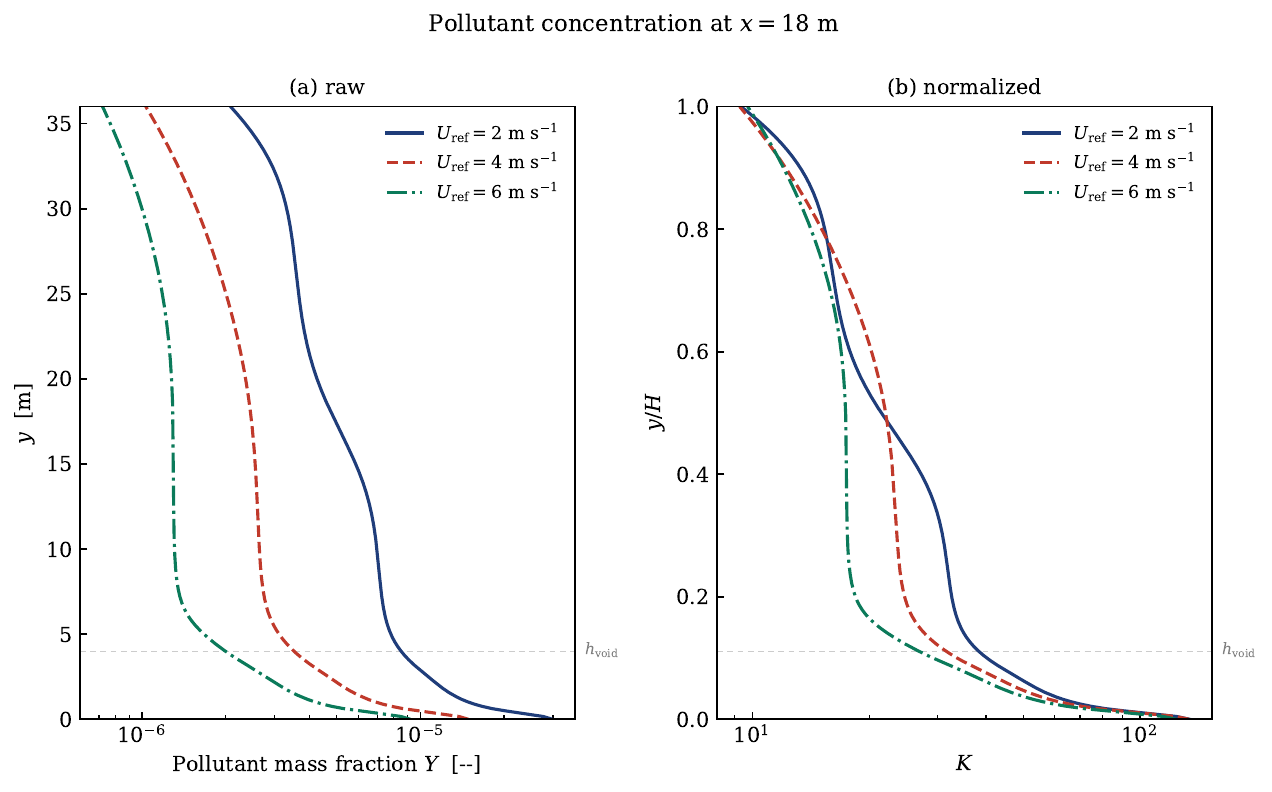}
    \caption{Pollutant concentration in the middle of the fourth canyon for different reference velocities}
    \label{fig:K-x=18}
\end{figure}

The influence of Reynolds number on pollutant dispersion is first examined through the vertical concentration profiles along the centerline of the fourth canyon, as presented in Figure \ref{fig:K-x=18}. For all three reference velocities, the pollutant mass fraction follows a similar vertical distribution, characterized by elevated concentrations near the ground and a progressive decrease toward the canyon roof. However, the concentration magnitude decreases substantially with increasing reference velocity. When expressed in terms of the dimensionless pollutant concentration $K$, the profiles exhibit a considerably closer agreement, particularly in the upper part of the canyon, while some differences remain within the lower recirculation region. This suggests that the normalized concentration distribution exhibits a weaker dependence on Reynolds number than the dimensional concentration.

\begin{figure}[h]
    \centering
    \includegraphics[width=\linewidth]{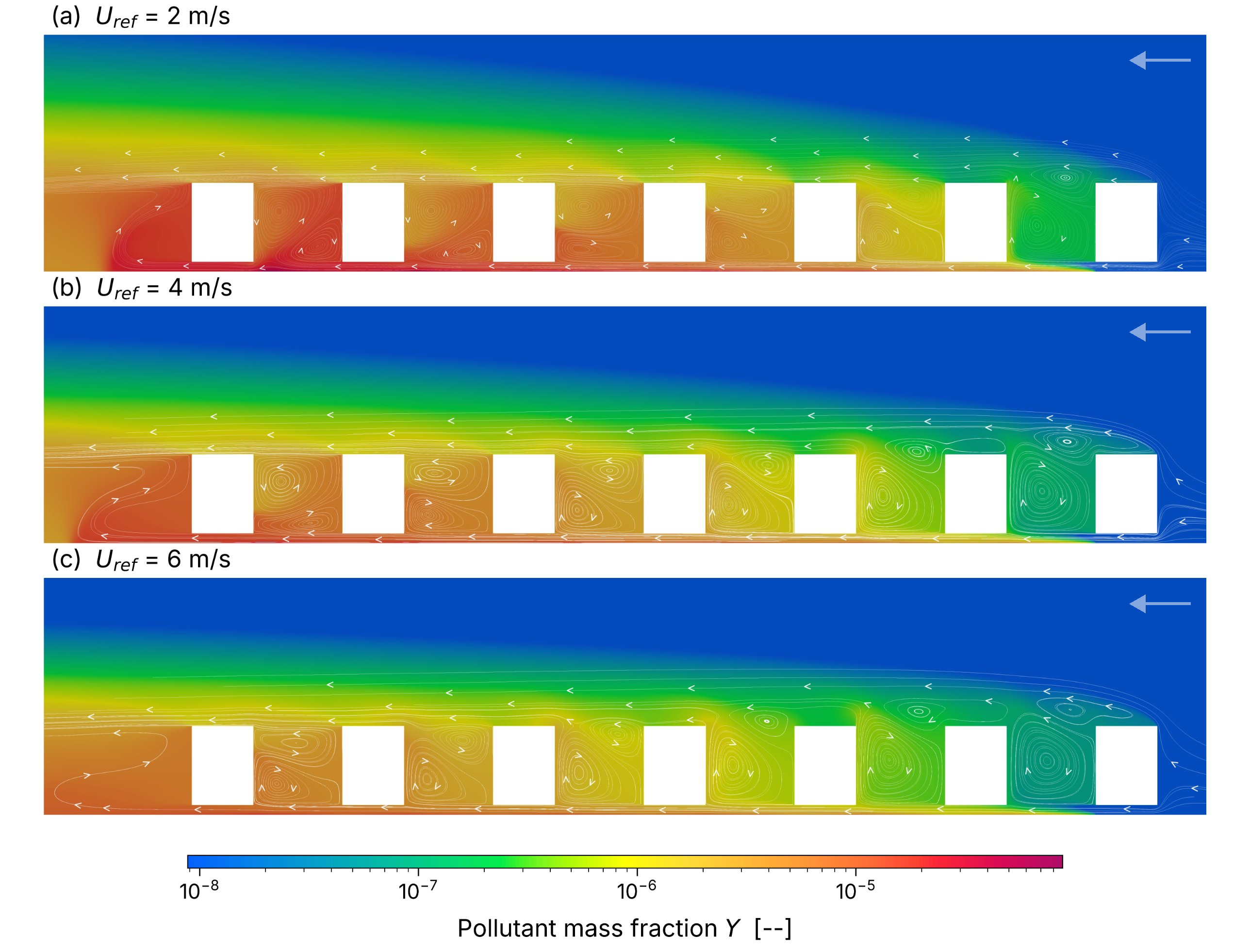}
    \caption{Pollutant mass fraction contours for different reference velocities}
    \label{fig:refvel-mf-contours}
\end{figure}

The influence of reference velocity on pollutant dispersion throughout the canyon array is further illustrated by the pollutant mass fraction contours in Figure \ref{fig:refvel-mf-contours}. Increasing $U_\mathrm{ref}$ from 2 to 6 $m/s$ results in a substantial reduction in pollutant concentration throughout the domain, while the overall spatial distribution remains qualitatively similar. This reduction can be attributed primarily to the enhancement of advective pollutant transport at higher flow velocities. For a fixed emission rate, increasing the reference velocity strengthens the transport of pollutants through the void decks and across the canyon array.

\begin{figure}[h]
    \centering
    \includegraphics[width=\linewidth]{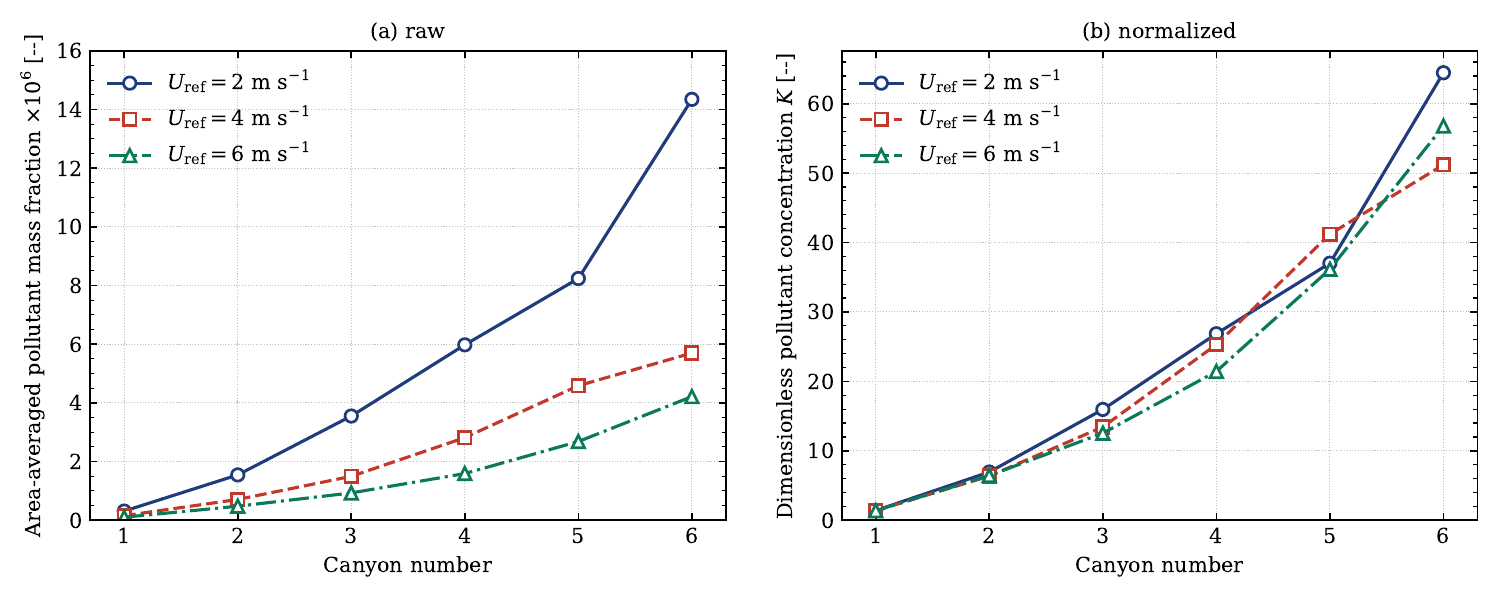}
    \caption{Pollutant concentration in every canyon for different reference velocities}
    \label{fig:ref_vel mf vs K values}
\end{figure}

These observations are quantified in Figure \ref{fig:ref_vel mf vs K values}(a), which presents the canyon-averaged pollutant mass fraction for the three reference velocities. A consistent reduction in pollutant concentration is observed with increasing reference velocity across all six canyons. Interestingly, despite this substantial reduction, the progressive accumulation observed toward the downstream canyons persists for all three cases, suggesting that the overall spatial distribution of pollutants remains strongly influenced by the arrangement of the buildings and the associated flow structures.

To distinguish the effect of increasing flow velocity from changes in the normalized pollutant distribution, Figure \ref{fig:ref_vel mf vs K values}(b) presents the corresponding canyon-averaged dimensionless concentration $K$. In contrast to the clear differences observed in the dimensional mass fractions, the normalized concentrations exhibit considerably closer agreement across the three cases. Nevertheless, differences remain, particularly in the downstream canyons, indicating that pollutant dispersion retains some sensitivity to Reynolds number. The persistence of the downstream accumulation pattern in both dimensional and normalized concentrations further suggests that pollutant transport between successive canyons is strongly governed by the geometric configuration and the associated recirculation structures.

Overall, these results indicate that increasing Reynolds number primarily reduces the magnitude of pollutant accumulation through enhanced advective transport, without fundamentally altering the overall downstream concentration pattern. The relatively close agreement between the dimensionless concentration distributions further suggests that the pollutant transport approaches an approximately Reynolds-number-independent behavior, although local differences in the flow structure and pollutant dispersion remain evident.
\FloatBarrier
\subsection {Sensitivity to the turbulent Schmidt number}
\label{sec:sc-results}
The turbulent Schmidt number $Sc_t$ governs the ratio of turbulent momentum diffusivity to turbulent scalar diffusivity and is an influential single parameter in the species transport equation (see Eq ~\ref{eq:species_transport}). To assess the sensitivity of the predicted pollutant concentrations to this parameter, the void-deck base case was repeated using $Sc_t=0.3$. The resulting canyon-averaged pollutant mass fractions are reported in Table~\ref{tab:schmidt-number}.

Since the turbulent Schmidt number represents the ratio of turbulent momentum diffusivity to turbulent mass diffusivity, decreasing $Sc_t$ increases the effective turbulent mass diffusivity, with an unchanged turbulent momentum field. This enhanced diffusion promotes pollutant redistribution away from regions of elevated concentration. As shown in Table~\ref{tab:schmidt-number}, reducing ($Sc_t$) from 0.7 to 0.3 results in lower canyon-averaged concentrations in canyons 2 through 6, with reductions ranging from 4.5\% to 28.1\%. However, the opposite behavior is observed in canyon 1, where the average concentration increases by 45.3\%. Despite this localized increase, the overall canyon-averaged concentration decreases by approximately 20\%.
\begin{table}[!htbp]
\centering
\caption{Sensitivity of the canyon-averaged mass fraction $Y_{\mathrm{NO_{2}}}\times 10^6$ to the turbulent Schmidt number for the void-deck configuration with $AR=1$.}
\label{tab:schmidt-number}
\renewcommand{\arraystretch}{1.3}
\setlength{\tabcolsep}{8pt}

\begin{tabular}{c c c c}
\hline
\textbf{Canyon}
& \textbf{$Sc_t=0.7$}
& \textbf{$Sc_t=0.3$}
& \textbf{Relative change (\%)} \\
\hline
1 & 0.311  & 0.452  & $+45.3$ \\
2 & 1.544  & 1.474  & $-4.5$  \\
3 & 3.551  & 3.016  & $-15.1$ \\
4 & 5.978  & 5.004  & $-16.3$ \\
5 & 8.239  & 6.933  & $-15.9$ \\
6 & 14.346 & 10.308 & $-28.1$ \\
\hline
All & 5.660 & 4.530 & $-20.0$ \\
\hline
\end{tabular}
\end{table}

\begin{figure}[h]
    \centering
    \includegraphics[width=\linewidth]{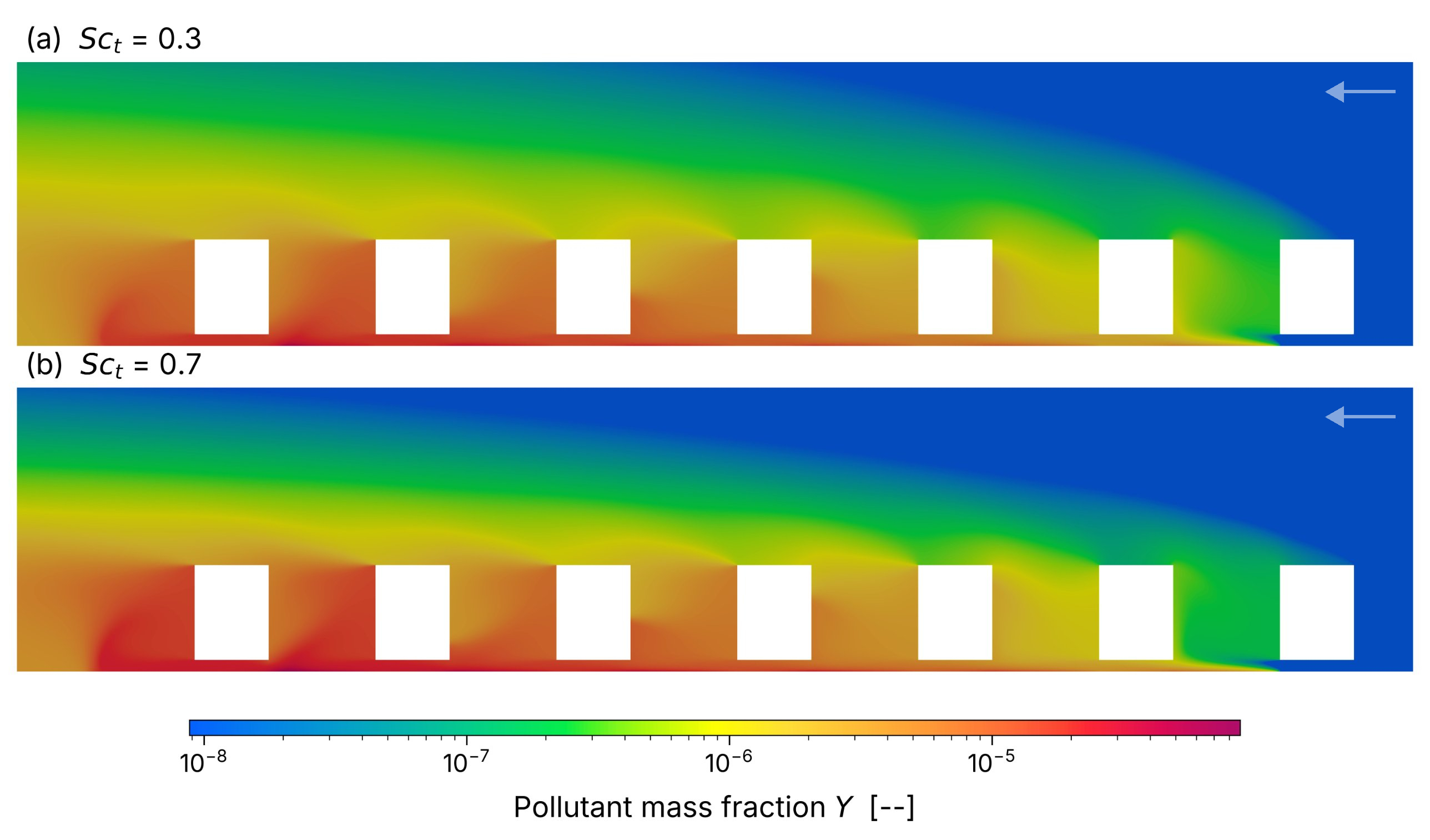}
    \caption{Mass fraction contours for the void-deck configuration ($AR=1$) for two values of $Sc_t$}
    \label{fig:mf-Sct}
\end{figure}

To further investigate this behavior, Figure~\ref{fig:mf-Sct} presents the pollutant mass fraction contours for both values of turbulent Schmidt numbers. The contours show that the lower value of ($Sc_t$) produces a more vertically dispersed pollutant distribution, with smoother concentration gradients extending above the building rooftops. This behavior is consistent with the enhanced turbulent mass diffusivity, which facilitates pollutant redistribution between the canyon interiors and the surrounding atmosphere. Consequently, the reduced concentrations observed in canyons 2 through 6 may be associated with enhanced vertical pollutant exchange, which limits the accumulation of pollutants along the street-canyon array.

As discussed in the preceding section (Is it still there?), the pollutant concentration within each canyon is governed by the combined contributions of local emissions, pollutant transport from upstream canyons, and exchange with the surrounding atmosphere. Canyon 1 differs from the remaining canyons because it is the first canyon encountered by the incoming flow and is therefore primarily influenced by its local emission source and the exchange with relatively clean incoming air. In contrast, canyons 2 through 6 receive pollutants transported from upstream canyons in addition to their own local emissions.

The increase in canyon-averaged concentration in canyon 1 at ($Sc_t=0.3$) may therefore be attributed to a different balance between turbulent redistribution and advective pollutant removal. In particular, the enhanced turbulent diffusion may transport a greater fraction of locally emitted pollutants from the near-ground source region toward the upper portions of the canyon, where the local flow structures and recirculation can influence their subsequent transport. As a result, fewer pollutants may be carried away by the flow through the void-deck openings, allowing relatively more pollutants to remain within the first canyon.

In the remaining canyons, pollutant accumulation from upstream sources becomes increasingly important. The stronger turbulent diffusion at ($Sc_t=0.3$) may allow more pollutants to spread vertically and reach the atmosphere above the buildings, reducing the amount transported to the following canyons. This could explain the lower average concentrations observed in canyons 2 through 6.

Overall, these findings demonstrate that the turbulent Schmidt number influences not only the magnitude of pollutant concentrations but also their spatial distribution across consecutive street canyons. While the general trend of progressive downstream accumulation remains unchanged, the sensitivity to ($Sc_t$) varies with canyon position, highlighting the different roles of local emissions, turbulent mass diffusion, and cumulative pollutant transport along the street.

\FloatBarrier
\subsection{Assessment of three-dimensional effects and spanwise building configuration}
\begin{figure}
    \centering
    \includegraphics[width=\linewidth]{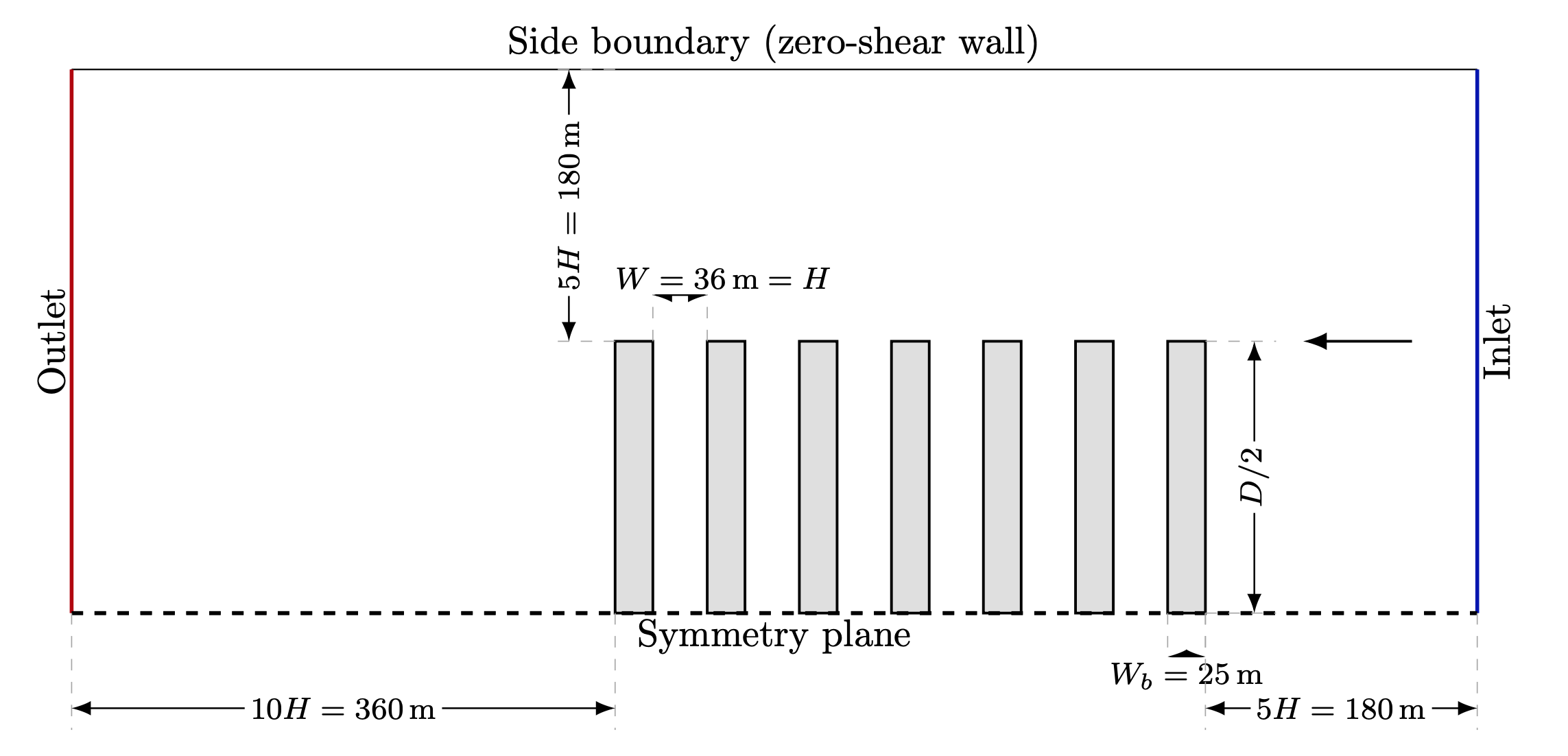}
    \caption{Top view of the three-dimensional computational domain containing
seven buildings and six street canyons.}
    \label{fig:3dgeometry}
\end{figure}

The two-dimensional simulations presented in the preceding sections assume that the street-canyon geometry extends indefinitely in the spanwise direction, thereby neglecting flow and pollutant transport around the lateral ends of buildings. To assess the influence of this assumption, additional three-dimensional simulations were performed for the baseline void-deck configuration ($AR=1$), considering finite building depths of $D=5H$, $D=10H$, and $D=20H$, where $H$ denotes the building height as shown in Figure~\ref{fig:3dgeometry} which represents the top view of the three-dimensional geometry.

\begin{figure}
    \centering
    \includegraphics[width=\linewidth]{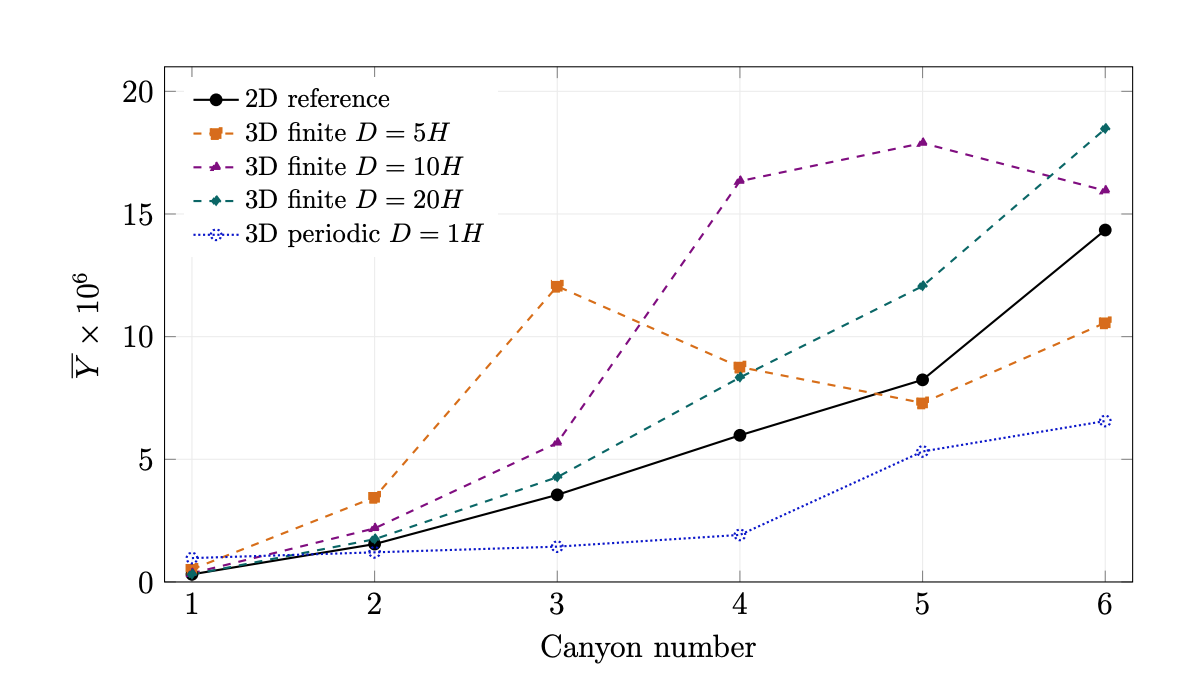}
    \caption{2D vs 3D canyon-averaged mass fractions for the void-deck configuration}
    \label{fig:2dvs3d}
\end{figure}

An additional three-dimensional configuration was investigated using periodic boundary conditions in the spanwise direction. In this case, the buildings have a spanwise depth of $D=H$, with an open clearance of $0.5H$ between each building end and the corresponding periodic boundary. Consequently, the total spanwise computational domain extends over $2H$, representing a periodically repeated arrangement of finite-depth buildings separated by lateral gaps of $H$. Unlike the finite-depth configurations, this arrangement permits the investigation of a repeating urban geometry with lateral flow pathways while avoiding the influence of external spanwise domain boundaries.
Figure~\ref{fig:2dvs3d} compares the pollutant mass fraction distributions across the six canyons for the two-dimensional and three-dimensional configurations. The three-dimensional finite-depth results are evaluated at the central vertical plane of the building array to facilitate comparison with the two-dimensional predictions.
For the two-dimensional configuration, the canyon-averaged pollutant mass fraction increases progressively from $0.311\times10^{-6}$ in the first canyon to $14.346\times10^{-6}$ in the sixth canyon. This behavior reflects the cumulative downstream pollutant accumulation associated with the interconnected void-deck openings. Introducing finite building depths modifies both the magnitude and spatial distribution of pollutant concentrations. In particular, the $D=5H$ configuration exhibits a non-monotonic distribution, with the highest concentration occurring in the third canyon, whereas the $D=10H$ configuration reaches its maximum in the fifth canyon. These differences indicate that the pollutant distribution is sensitive to the spanwise extent of the buildings.
For the $D=20H$ configuration, the progressive downstream accumulation observed in the two-dimensional simulations is recovered, with the pollutant mass fraction increasing from $0.304\times10^{-6}$ in canyon 1 to $18.471\times10^{-6}$ in canyon 6. The upstream concentrations exhibit relatively close agreement with the two-dimensional predictions, while larger deviations occur farther downstream. In particular, the concentrations in canyons 4, 5, and 6 are approximately 39\%, 46\%, and 29\% higher, respectively, than their two-dimensional counterparts. The agreement in the overall accumulation pattern indicates that the two-dimensional model successfully captures the dominant streamwise pollutant transport behavior for sufficiently long buildings, despite differences in the predicted concentration magnitudes.
The differences between the finite-depth configurations suggest that lateral building-end effects may influence pollutant redistribution and exchange between successive canyons. In contrast to the two-dimensional configuration, where the primary transport pathways are restricted to the void-deck openings and the canyon roofs, finite-depth buildings introduce additional pathways around their lateral ends. The observed sensitivity to building depth further highlights the role of spanwise geometry in shaping the pollutant distribution, particularly for shorter buildings.
The spanwise-periodic configuration provides an additional perspective on the influence of building arrangement. Despite the substantially shorter building depth ($D=H$), the periodic simulation retains an overall downstream increase in pollutant concentration, from $0.973\times10^{-6}$ in the first canyon to $6.561\times10^{-6}$ in the sixth canyon. This finding reinforces the persistence of downstream pollutant accumulation across different three-dimensional building configurations, indicating that the phenomenon is not restricted to the idealized two-dimensional representation.
The magnitude and distribution of pollutant concentrations nevertheless differ from the two-dimensional predictions. For example, the concentration in canyon 6 is approximately 54\% lower than in the two-dimensional configuration. Unlike the finite-depth cases, the periodic configuration represents a different spanwise urban morphology, in which the repeating lateral openings allow additional flow pathways around the buildings. Accordingly, this case provides useful insight into how the spanwise arrangement of buildings may modify pollutant transport and redistribution across the canyon array.
Overall, the three-dimensional simulations support the principal finding of the two-dimensional investigation: interconnected void-deck buildings can promote downstream pollutant accumulation across consecutive street canyons. In particular, the $D=20H$ configuration reproduces the progressive accumulation pattern observed in 2D, while the spanwise-periodic configuration exhibits a similar overall downstream increase despite its substantially different geometry. These observations indicate that the main accumulation mechanism identified in the two-dimensional simulations remains relevant in three-dimensional configurations. At the same time, the variation in concentration magnitude and spatial distribution highlight the influence of building depth and lateral flow pathways, providing additional context for interpreting pollutant dispersion in realistic urban arrangements.

\subsection{Comparison among the $k$-$\varepsilon$ turbulence models}
\label{sec:turbulence}
\begin{figure}[h]
    \centering
    \includegraphics[width=\linewidth]{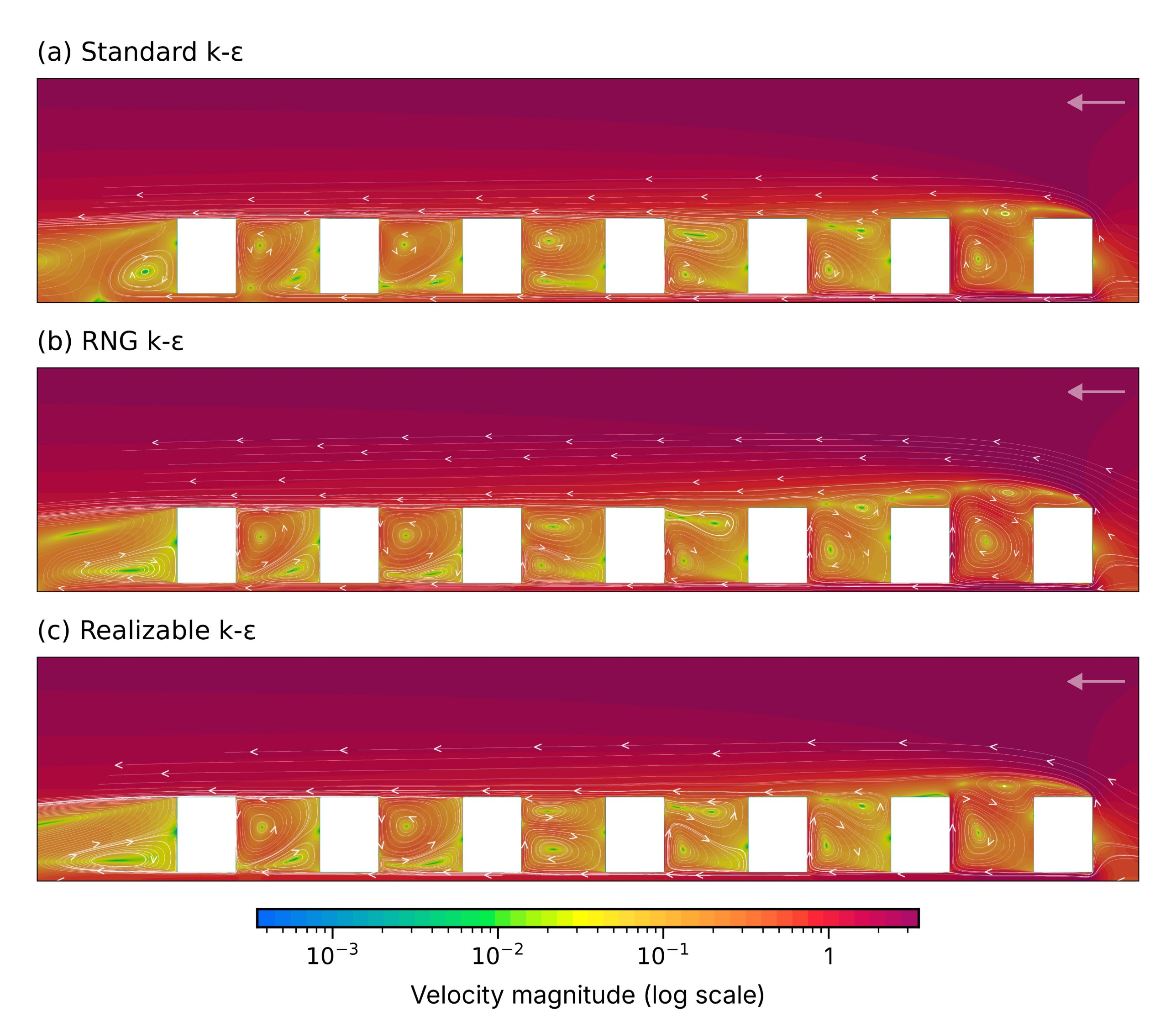}
    \caption{Velocity contours (log scale) and streamlines among the three tested $k$-$\varepsilon$ turbulence models}
    \label{fig:turbulence-velocity}
\end{figure}

This section examines the sensitivity of the flow field and pollutant dispersion to the choice of turbulence model. In addition to the standard $k$-$\varepsilon$ model, two alternative formulations were tested: RNG and realizable $k$-$\varepsilon$.
Figure~\ref{fig:turbulence-velocity} compares the velocity magnitude contours and streamlines obtained using the standard, RNG, and realizable $k$-$\varepsilon$ turbulence models. All three models predict similar overall flow patterns, characterized by relatively high velocities above the rooftops, airflow through the ground-level openings, and recirculation within the canyons. However, differences appear in the development and arrangement of the vortices. In particular, the standard $k$-$\varepsilon$ model predicts a more established upper recirculation structure in the upstream canyons, whereas the RNG and realizable models show differences in vortex position and extent. Despite these local variations, the velocity magnitude distributions remain broadly similar across the three models.

\begin{figure}[h]
    \centering
    \includegraphics[width=\linewidth]{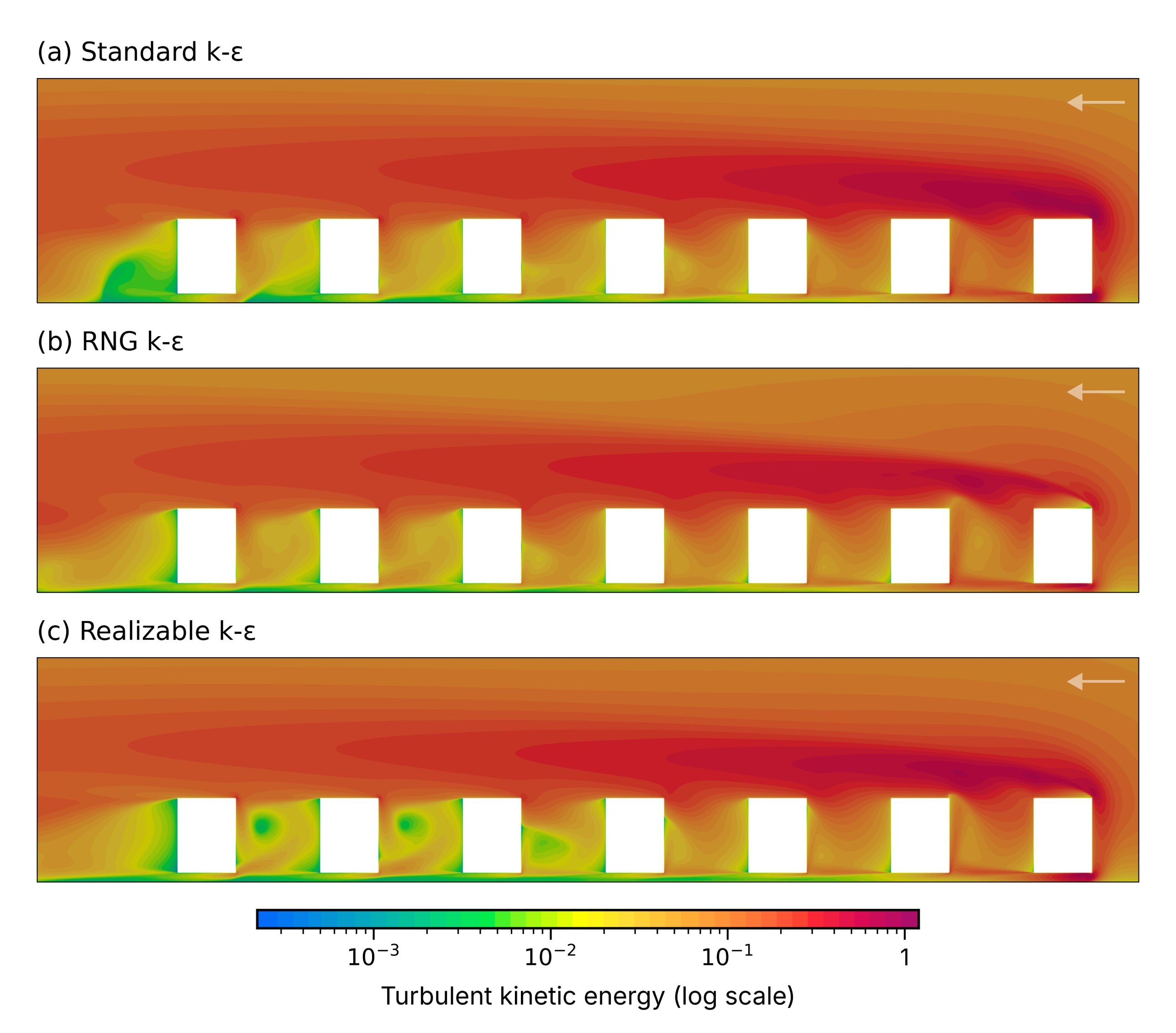}
    \caption{Turbulent Kinetic Energy (log scale) among the three tested $k$-$\varepsilon$ turbulence models}
    \label{fig:turbulence-tke}
\end{figure}

Figure~\ref{fig:turbulence-tke} compares the turbulent kinetic energy distributions predicted by the standard, RNG, and realizable $k$-$\varepsilon$ models. Although the three models exhibit broadly similar TKE patterns, noticeable differences appear in the magnitude and spatial distribution of turbulent kinetic energy. Near the first building, the standard $k$-$\varepsilon$ model predicts a more pronounced region of elevated TKE, while the realizable model exhibits distinct regions of lower TKE within the upstream canyons. Differences are also observed above the rooftops and near the downstream end of the array, where the extent and location of high-TKE regions vary between models. These observations indicate that, despite the similarities in their predicted mean flow fields, the turbulence models produce different distributions of turbulent fluctuations within and around the canyon array.

\begin{figure}[h]
    \centering
    \includegraphics[width=\linewidth]{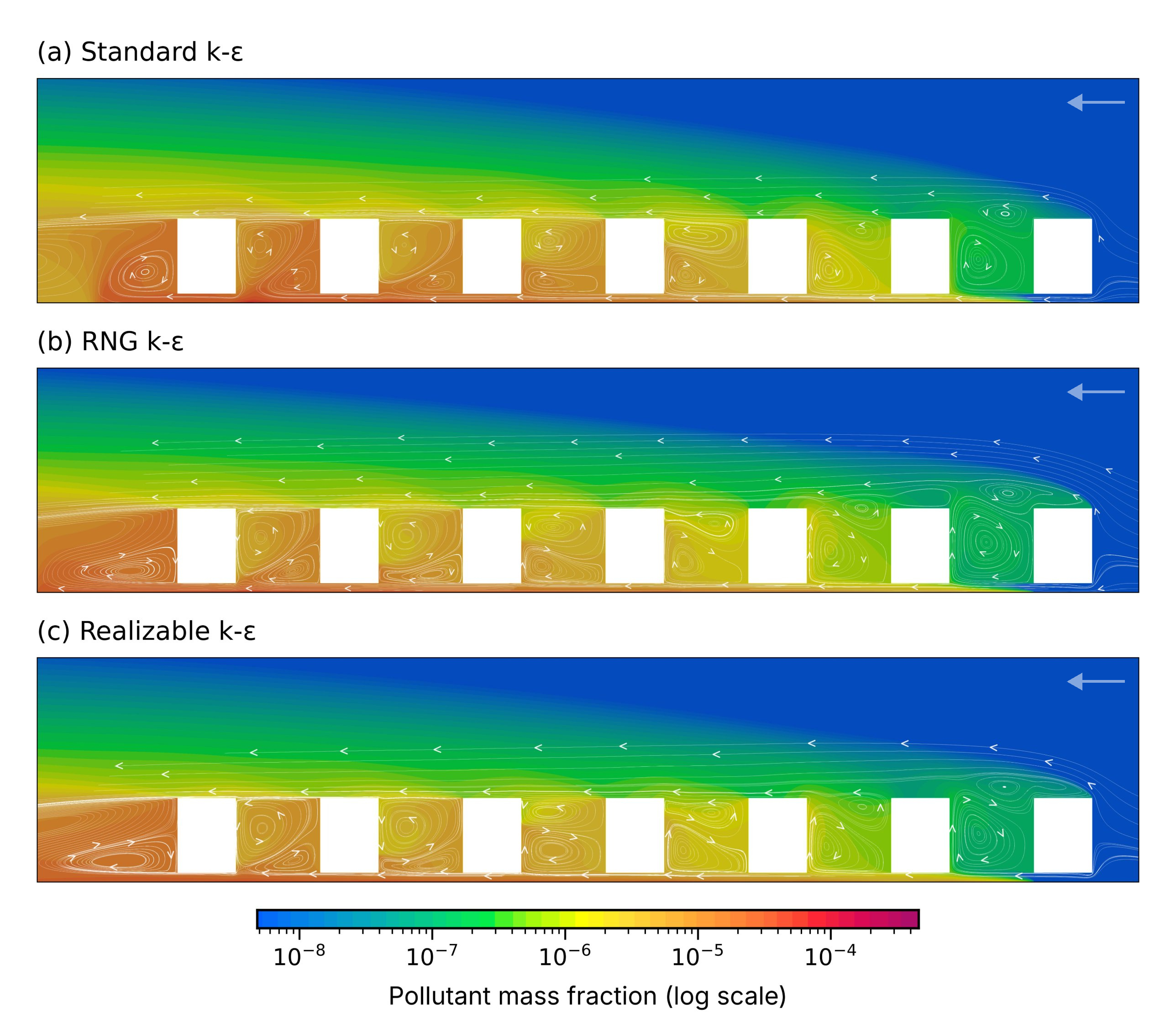}
    \caption{Pollutant mass fraction (log scale) among the three tested $k$-$\varepsilon$ turbulence models}
    \label{fig:turbulence-mf}
\end{figure}

The differences in the flow structures and turbulent kinetic energy distributions discussed above directly influence pollutant transport within the canyon array. To further examine pollutant dispersion, Figure~\ref{fig:turbulence-mf} compares the pollutant mass fraction contours overlaid with streamlines for the three turbulence models, while Table~\ref{tab:turbulence-closure} presents the corresponding canyon-averaged mass fractions, allowing a quantitative comparison of the predicted pollutant concentrations.

\begin{figure}
    \centering
    \includegraphics[width=\linewidth]{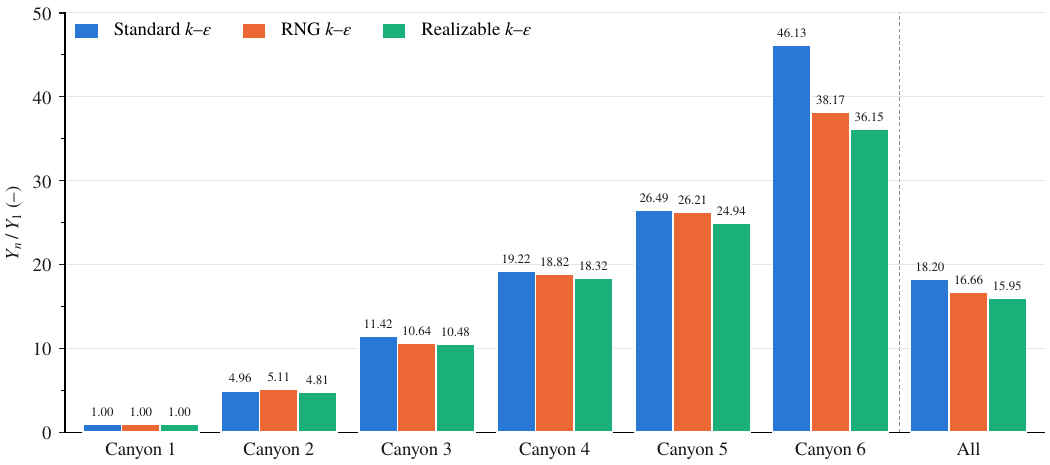}
    \caption{area-averaged mass fractions normalized by the mass fraction of the first canyon for all three turbulence models}
    \label{fig:turbulence-mf-normalized}
\end{figure}

All three models reproduce the qualitative downstream accumulation pattern, but the predicted concentration magnitudes differ substantially. The gap between the models widens from canyon 1 to canyon 6 as quantified in Table~\ref{tab:turbulence-closure}. The differences between the turbulence models become more pronounced in the downstream canyons, where pollutant accumulation is greater. This suggests that the predicted pollutant distribution in these canyons is more sensitive to the choice of turbulence model.
To quantify pollutant accumulation and allow a fair comparison between the turbulence models, the mass fraction in each canyon is normalized by that of the first canyon. The resulting ratio represents the relative increase in pollutant concentration along the canyon array. The results are presented in Figure~\ref{fig:turbulence-mf-normalized}. The three turbulence models predict close mass fraction ratios in the first four canyons, with differences becoming more apparent from the fifth canyon onward and reaching their maximum in the sixth canyon. The mass fraction ratios averaged across the entire canyon array also remain relatively close among the three models.

\begin{table}[h]
\centering
\caption{Sensitivity of the canyon-averaged concentration to the turbulence model for the void-deck configuration with $AR=1$.}
\label{tab:turbulence-closure}
\renewcommand{\arraystretch}{1.3}
\setlength{\tabcolsep}{8pt}

\begin{tabular}{c c c c}
\hline
\textbf{Canyon}
& \textbf{Standard $k$-$\varepsilon$}
& \textbf{RNG $k$-$\varepsilon$}
& \textbf{Realizable $k$-$\varepsilon$} \\
\hline
1 & 0.311 & 0.215 & 0.218 \\
2 & 1.544 & 1.098 & 1.049 \\
3 & 3.551 & 2.287 & 2.284 \\
4 & 5.978 & 4.046 & 3.994 \\
5 & 8.239 & 5.634 & 5.437 \\
6 & 14.346 & 8.207 & 7.880 \\
\hline
All & 5.660 & 3.581 & 3.476 \\
\hline
\end{tabular}
\end{table}

These results indicate that all three turbulence models predict a similar downstream pollutant accumulation trend, although the magnitude of accumulation varies between models, particularly in the last canyon. Therefore, while the choice of turbulence model influences the quantitative predictions, the overall accumulation behavior remains consistent across the three models.

\section{Conclusion}
This study numerically investigated airflow and pollutant dispersion in consecutive urban street canyons formed by grounded and void-deck buildings, emphasizing on the pollutant transport between canyons and the effect of the canyon's aspect ratio. A steady Reynolds-averaged Navier–Stokes (RANS) framework, coupled with a passive scalar transport was employed to simulate a six-canyon array. The numerical approach was assessed against experimental measurements for an isolated street canyon, and additional sensitivity analyses were performed to examine the influence of the approaching wind velocity, turbulent Schmidt number, turbulence model, and three-dimensional building configuration.

The results demonstrate that introducing void decks fundamentally modifies the airflow structure and pollutant transport mechanisms within consecutive street canyons. While grounded buildings exhibit a predominantly single-vortex recirculation structure within each canyon, void-deck buildings generate two counter-rotating vortices due to the interaction of the above-roof flow and the near-ground through-flow. The void-deck openings establish a continuous transport pathway between adjacent canyons, facilitating pollutant redistribution along the building array. However, the near-ground flow progressively weakens downstream reflected in the decreasing velocity magnitude in the downstream void decks, accompanied by increasing pollutant accumulation. At the baseline aspect ratio (AR = 1), void decks reduce the array-averaged pollutant mass fraction by approximately 15\% relative to grounded buildings. Nevertheless, this overall reduction is accompanied by a highly nonuniform pollutant distribution, with the concentration in the sixth void-deck canyon exceeding that in the first by a factor of approximately 46.

The source-decomposition analysis further reveals a fundamental difference in pollutant accumulation between the two building configurations. In grounded canyons, pollutant concentrations are predominantly governed by local emissions, whereas void-deck canyons become increasingly influenced by pollutants transported from upstream sources. At $AR = 1$, upstream emissions account for approximately 92\% and 90\% of the pollutant concentrations in the fifth and sixth void-deck canyons, respectively, compared with only 22\% and 23\% in their grounded counterparts. These findings declare that pollutant concentration within an individual canyon does not necessarily reflect an effective pollutant removal from the entire canyon array, since fractions of the pollution can be transferred and trapped in downstream canyons.

The effectiveness of void decks also exhibits a strong dependence on canyon geometry. Relative to grounded buildings, the array-averaged pollutant mass fraction decreases by approximately 10\%, 15\%, and 69\% at $AR$ = 0.5, 1, and 2, respectively. However, the pedestrian-layer concentrations within the lower 2 $m$ of the void-deck canyons exhibit a non-monotonic dependence on aspect ratio. Among the configurations investigated, $AR = 2$ produces the lowest pedestrian-layer concentration, approximately 25\% below that of $AR = 1$. This distinction highlights the importance of evaluating pollutant dispersion at different spatial scales, since a reduction in whole-canyon average concentration does not necessarily imply a corresponding improvement in pollutant conditions near pedestrian level.

Increasing the reference wind velocity from 2 to 4 to 6 $m/s$ reduces pollutant concentrations throughout the canyon array, while the normalized flow and concentration distributions remain close, especially for the case of 4 and 6 $m/s$. The persistent downstream accumulation across all investigated velocities indicates that the overall pollutant transport pattern is primarily governed by the geometric connectivity and associated flow structures.
Sensitivity analyses further demonstrate that the turbulent Schmidt number and turbulence closure influence the predicted concentration magnitudes. Nevertheless, the three investigated $k$–$\varepsilon$ models consistently reproduce the downstream accumulation trend, supporting the qualitative robustness of the identified transport mechanism.

Additionally, three-dimensional simulations confirm that downstream pollutant accumulation is not restricted to the idealized two-dimensional representation, although its magnitude and spatial distribution depend on building depth and the availability of lateral flow pathways. For sufficiently long buildings ($D = 20H$), the progressive accumulation pattern observed in two dimensions is recovered, whereas shorter finite-depth configurations exhibit more complex concentration distributions. These differences emphasize the importance of spanwise geometry when extending the findings to realistic urban configurations.

Overall, the results show that while void decks can reduce the average pollutant concentration across a series of street canyons, they also allow pollutants to travel from one canyon to another and accumulate farther downstream. Therefore, improved ventilation or lower average pollutant concentrations do not necessarily imply better air quality in every canyon. When evaluating the effectiveness of void decks, it is important to consider not only the overall reduction in pollutant concentration but also how pollutants are distributed across individual canyons and at pedestrian level.
Future studies considering more realistic three-dimensional urban geometries, different wind directions, and unsteady flow conditions would help determine how these findings extend to real urban environments.